\documentclass[conf]{new-aiaa}
\usepackage[utf8]{inputenc}

\usepackage{graphicx}
\usepackage{amsmath}

\usepackage{amsthm}
\newtheorem{theorem}{Theorem}
\usepackage{mathtools}
\mathtoolsset{showonlyrefs=true} 

\usepackage[version=4]{mhchem}
\usepackage{siunitx}
\usepackage{longtable,tabularx}

\usepackage{bm}
\usepackage{float}
\usepackage{placeins}
\usepackage{url}
\usepackage{hyperref}
\usepackage{subcaption}
\usepackage{booktabs}
\usepackage[ruled,vlined,linesnumbered]{algorithm2e}

\newcommand{\bbR}{\mathbb{R}}

\newcommand{\bx}{\bm{x}}
\newcommand{\bu}{\bm{u}}

\newcommand{\trans}{^\top}


\usepackage[table]{xcolor}
\definecolor{caltechblue}{rgb}{0,0.2314,0.5}
\definecolor{caltechgreen}{rgb}{0,0.3451,0.3137}
\definecolor{caltechorange}{rgb}{1,0.4235,0.0406}
\definecolor{caltechred}{rgb}{0.4805,0.1875,0.2422}
\definecolor{blue}{rgb}{0,0.2314,0.2980}
\definecolor{orange}{rgb}{1,0.4235,0.0406}
\definecolor{hiroyellow}{RGB}{188,189,34}
\definecolor{hiroblue}{RGB}{23,190,207}
\definecolor{uiucblue}{RGB}{22,66,125}
\definecolor{uiucgrayblue}{RGB}{111,175,199}

\usepackage{enumitem} 
\setlist[enumerate,1]{leftmargin=20pt,itemsep=2pt,parsep=1pt,topsep=4pt,font=\bfseries,label={\color{uiucblue}{(\arabic*)}}} 
\setlist[enumerate,2]{leftmargin=3pt,itemsep=2pt,parsep=0pt,label=$\circ$} 
\setlist[enumerate,3]{leftmargin=10pt,itemsep=2pt,parsep=0pt,label=*}  

\title{Contractive Transformers for Three-Body Trajectory Optimization with Conformally Certified Predictions}

\author{Tanayot Ngonsamrong\footnote{Ph.D. Student, Department of Aerospace Engineering, University of Illinois Urbana-Champaign, Urbana, IL 61801.} and Hiroyasu Tsukamoto\footnote{Assistant Professor, Department of Aerospace Engineering, University of Illinois Urbana-Champaign, Urbana, IL 61801.}}
\affil{Department of Aerospace Engineering, The Grainger College of Engineering,\\University of Illinois Urbana-Champaign, Urbana, IL 61801}

\begin{document}

\maketitle

\begingroup
\renewcommand{\thefootnote}{}
\footnotetext{Copyright \copyright\ 2027 by the American Institute of Aeronautics and Astronautics, Inc. All rights reserved.}
\endgroup

\begin{abstract}
Trajectory optimization in the Earth--Moon circular restricted three-body problem (CR3BP) is sensitive to initialization due to its chaotic nature, posing a challenge for learning-based methods to provide accurate warm starts.
This paper presents the \emph{contractive transformer}, a transformer trained on perturbed state histories and feedback-corrected control targets generated in closed loop along optimized reference trajectories.
Still, at inference, the model generates controls directly from state histories and mission specifications \emph{without requiring the reference trajectory or its feedback gains}.
The predicted controls are used to initialize nonlinear trajectory optimization solvers, e.g., a hybrid iterative linear quadratic regulator/differential dynamic programming solver. By integrating conformal prediction with contraction analysis, we show that the closed-loop trajectory tracking errors are geometrically bounded at all time steps with a prescribed probability under exchangeability.

On 1,000 held-out test CR3BP problems, the contractive transformer reduces the 80th-percentile terminal position and mean tracking errors by 97.0\% and 94.1\%, respectively, relative to a baseline transformer, with comparable total $\Delta V$. 
When warm-started with a trajectory generated by the contractive transformer, the solver succeeds on 999 of the 1,000 test problems.
Across these cases, the solver requires 51.9\% fewer iterations on average than when initialized with a parabolic trajectory.
Numerical evaluation of the conformally certified tracking error bounds shows that, at the nominal coverage level of 80\%, the contractive transformer yields maximum calibrated bounds approximately 22 times smaller than those of the baseline transformer.
These results demonstrate improved trajectory prediction and reduced optimization iteration counts, together with formal probabilistic tracking error bounds, despite the chaotic nature of the CR3BP.
\end{abstract}

\section{Nomenclature}

{\renewcommand{\arraystretch}{1.0}
\noindent\begin{longtable*}{@{}l @{~=~} p{0.72\linewidth}@{}}
$k, j$ & trajectory time-step index and solver iteration index, respectively \\
$N$ & number of control intervals in a transfer \\
$\Delta t$ & integration time step, s \\
$\bm{r}_k, \bm{v}_k$ & position (km) and velocity (km/s) in the Earth--Moon rotating barycentric~frame \\
$\bx_I, \bx_f$ & initial and target terminal states, respectively \\
$\bm{r}_f, \bm{v}_f$ & position and velocity components of the target terminal state \\
$\bx_k, \bar{\bx}_k$ & spacecraft state and optimal reference state at time step $k$ \\
$\bu_k, \bar{\bu}_k$ & applied and optimal control accelerations, km/s$^2$ \\
$f$ & discrete-time CR3BP dynamics, $\bx_{k+1}=f(\bx_k,\bu_k)$ \\
$\Delta V$ & total velocity increment over a transfer, km/s \\
$\bm{c}$ & terminal position residual, $\bm{r}_N-\bm{r}_f$, km \\
$R, Q_f$ & control-effort and terminal-state weighting matrices, respectively \\
$Q_{\mathrm{LQR}}$ & state-tracking-error weighting matrix in the TV-LQR cost \\
$\bm{e}_k$ & state tracking error, $\bx_k-\bar{\bx}_k$ \\
$K_k$ & feedback gain in the iLQR/DDP update or the TV-LQR tracking law \\
$\bu_k^{\mathrm{target}}$ & feedback-corrected training control, $\bar{\bu}_k-K_k\bm{e}_k$ \\
$\bm{d}_k$ & acceleration disturbance applied during training rollouts, km/s$^2$ \\
$\Delta\bm{r}_k, \Delta\bm{v}_k$ & position and velocity relative to the target, $\bm{r}_k-\bm{r}_f$ and $\bm{v}_k-\bm{v}_f$ \\
$\tau_k$ & normalized remaining transfer time supplied to the transformer \\
$W_k, B_k$ & metric-weighted state tracking error and its upper bound at time step $k$, respectively \\
\end{longtable*}}
\setcounter{table}{0}

\section{Introduction}
\label{sec:intro}

\begin{figure}[H]
    \centering
    \includegraphics[width=1\linewidth]{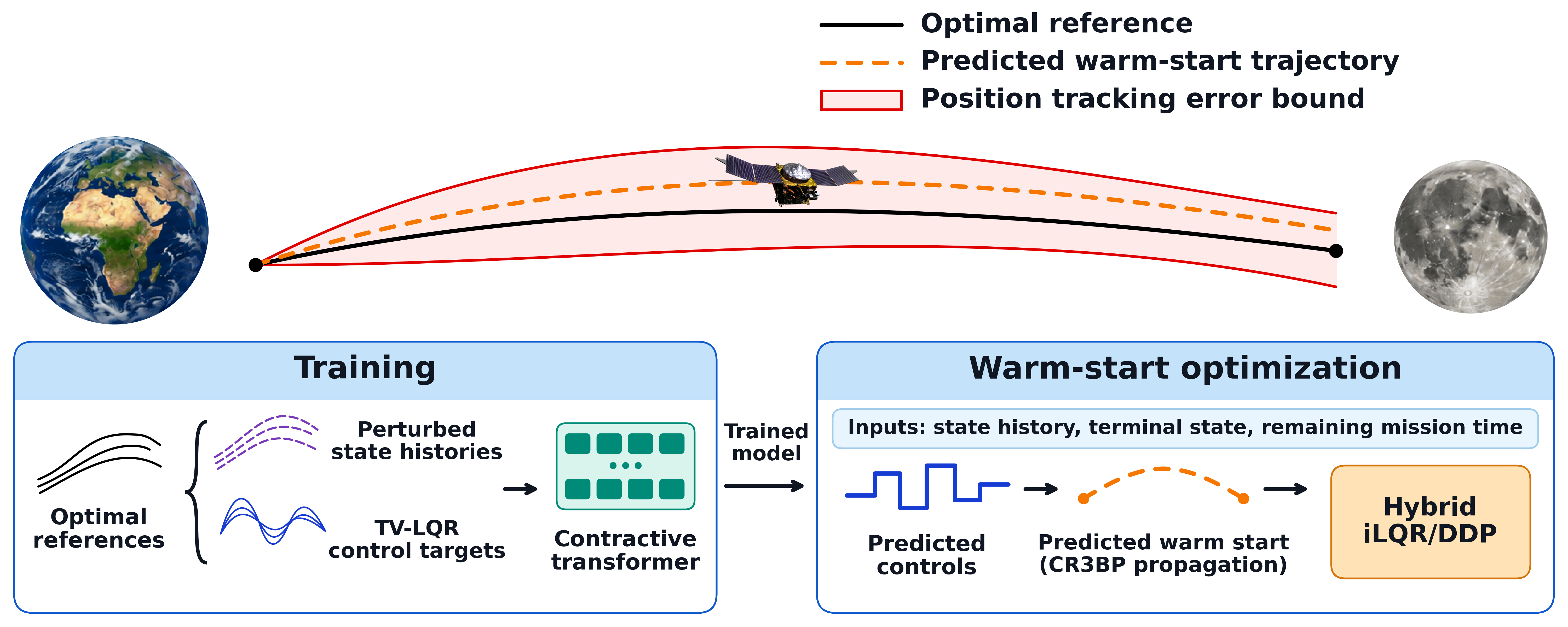}
    \caption{Contractive transformer for warm-starting CR3BP trajectory optimization. During training, perturbed state
    histories are paired with TV-LQR feedback-corrected control
    targets. At inference, the transformer predicts controls from
    the state history, terminal state, and remaining mission time.
    Propagating these controls through the nonlinear CR3BP dynamics
    yields the warm-start trajectory (dashed orange) tracking the optimal reference (solid black) for the hybrid
    iLQR/DDP solver. With contraction analysis and conformal prediction, we show that the tracking error between these trajectories is geometrically bounded (red-shaded region) with a prescribed probability.}
    \label{fig:approach_overview}
\end{figure}

Trajectory optimization is a critical
component of cislunar spacecraft operations. The circular
restricted three-body problem (CR3BP) is commonly used to describe spacecraft motion under the gravitational
influence of both Earth and Moon, assuming circular orbits of the two primary bodies about their common barycenter~\cite{szebehely1967theory}. However, the nonlinear and potentially chaotic nature of the CR3BP makes the design of optimal transfer trajectories challenging. Small errors can be substantially amplified nonlinearly during trajectory propagation~\cite{koon2008dynamical,fitzpatrick2012introduction}, making the convergence of trajectory optimization solvers highly sensitive to the quality of the initial guess. Several studies have therefore explored specialized initialization and optimization strategies for low-thrust Earth--Moon transfers~\cite{pierson1994three,betts2003optimal,ozimek2010low} to facilitate the solver
convergence toward fuel-efficient solutions. 

Such initial guesses can be used with numerical methods such as sequential convex programming~(SCP)~\cite{rosen1966iterative,boyd2004convex,kayama2022low},
iterative linear quadratic regulation~(iLQR)~\cite{li2004iterative,cuevas2022relative}, and differential
dynamic programming~(DDP)~\cite{Mayne1966ASG,jacobson1970differential,ohno1978new}.
SCP solves a sequence of convex subproblems constructed from
local approximations of the dynamics and constraints, allowing state and control trajectories to be optimized jointly. Trust regions are commonly used to restrict updates to regions where the local approximations remain useful.
In contrast, rollout-based iLQR and DDP methods update the
control sequence through backward recursions and obtain the corresponding state trajectories by propagating the nonlinear dynamics during each forward pass.
DDP retains second-order derivatives of the dynamics in its
backward pass, whereas iLQR omits these terms to reduce
computational cost per iteration. Under appropriate regularity conditions and sufficiently
accurate initialization, DDP can achieve local quadratic
convergence~\cite{murray1984differential,liao1991convergence}.
While our framework is agnostic to the choice of trajectory optimization solver, this paper adopts a hybrid iLQR/DDP solver, building on the use of hybrid DDP in spacecraft trajectory optimization~\cite{lantoine2012hybrid,aziz2019hybrid}, to minimize control effort subject to a terminal position constraint.
It uses iLQR to reduce computational cost
during the initial optimization stages and DDP to exploit
its rapid local convergence as the trajectory approaches
a local solution. Nevertheless, even with efficient optimization solvers, obtaining sufficiently accurate warm starts entirely onboard remains challenging due to limited spacecraft computational resources.

Learning-based methods offer a promising approach to
addressing this challenge~\cite{izzo2019survey}. 
For example, support vector
machines~\cite{cassioli2012machine}, deep neural
networks~\cite{yin2020low,banerjee2020learning},
reinforcement learning~\cite{das2020rapid,sullivan2023designing}, diffusion models~\cite{graebner2025global}, and transformers~\cite{guffanti2024transformerstrajectoryoptimizationapplication,celestini2025generalizable,takubo2025towards} have been
explored for warm-starting/accelerating spacecraft trajectory optimization. Given the widespread use of transformers~\cite{vaswani2023attentionneed} for capturing long-range dependencies in sequential data, this paper investigates their use in generating warm starts for trajectory optimization under CR3BP dynamics. 
However, due to its inherently chaotic nature, even small learning errors can lead to substantial deviations in the predicted trajectories. Learning to ensure robustness to these errors \emph{without access to the optimal reference trajectory} is a nontrivial task. Prior work~\cite{tsukamoto2024neural,tsukamoto2021learning} has demonstrated that \emph{contraction}~\cite{lohmiller1998contraction}, a dynamical property that characterizes the incremental exponential convergence of neighboring trajectories \emph{without knowing the optimal reference trajectory at runtime}, can help mitigate such cumulative learning errors. This motivates us to examine whether feedback-corrected training improves and certifies trajectory prediction while reducing the number of solver iterations required for Earth--Moon transfers.

We propose the \emph{contractive transformer}, a transformer
that learns to mitigate trajectory deviations in closed loop through training on perturbed state histories and feedback-corrected control targets, as illustrated in Fig.~\ref{fig:approach_overview}. In training, optimal reference trajectories are generated using
the hybrid iLQR/DDP solver, and time-varying linear quadratic
regulator (TV-LQR) gains are computed along each reference.
Small acceleration disturbances are applied during
training-data generation to generate states that deviate from the reference trajectories. The gains are then used to construct
feedback-corrected control targets for these states.
This enables our transformer to learn feedback-corrective
behavior even when the propagated trajectory deviates from its
reference due to its own learning error or external disturbances. 
Most importantly, at inference, the transformer predicts control sequences only from the available state history, the terminal state, and the
remaining-step feature, \emph{without requiring the optimal reference trajectories or the TV-LQR feedback
gains as inputs}. The predicted controls are propagated through the nonlinear
dynamics to generate trajectories and initialize subsequent
optimization. 
By combining conformal prediction~\cite{2022_Vovk_CP-book,2008_Shafer_CP-tutorial,angelopoulos2022gentleintroductionconformalprediction} with contraction analysis~\cite{lohmiller1998contraction}, we further establish probabilistic bounds on the resulting closed-loop trajectory tracking errors.

In summary, we present the following as the main contributions of this paper:
\begin{enumerate}
    \item the \emph{contractive transformer}, a nonlinear feedback-correction-based transformer for warm-starting Earth--Moon trajectory optimization under CR3BP dynamics;
    \item theoretically valid upper bounds on the simplified contraction metric-weighted state tracking error and the Euclidean position tracking error, with statistical coverage guarantees over the entire trajectory horizon; and
    \item empirical comparisons of (i) trajectory prediction accuracy and certified tracking error bounds for the contractive and baseline transformers and (ii) hybrid iLQR/DDP iteration counts for contractive-transformer warm starts and parabolic cold starts.
\end{enumerate}

\section{Preliminaries}
\label{sec:problem}

\subsection{Earth--Moon Circular Restricted Three-Body Problem}

The CR3BP describes the
motion of a body of negligible mass under the gravitational
influence of two primary bodies moving in circular orbits about
their common barycenter \cite{parker2014low}. It models the Earth and Moon as point
masses with constant separation and angular velocity, neglecting
the spacecraft's gravitational influence on the primaries and
gravitational perturbations from other celestial bodies. This paper uses a rotating barycentric frame whose $x$-axis points from
the Earth toward the Moon, whose $z$-axis aligns with the
primaries' orbital angular momentum, and whose $y$-axis completes
a right-handed coordinate system.
Let $\bm{r}=[r_x,r_y,r_z]\trans\in\bbR^3$ and
$\bm{v}=[v_x,v_y,v_z]\trans\in\bbR^3$ denote the spacecraft
position and velocity in this frame, respectively.
The frame rotates with constant angular velocity
$\bm{\omega}=[0,0,\omega]\trans$, where
\begin{equation}
    \omega=\sqrt{\frac{\mu_1+\mu_2}{a^3}},
\end{equation}
$\mu_1$ and $\mu_2$ are the gravitational parameters of the
Earth and Moon, and $a$ is their separation distance. Applying the transport theorem yields the controlled equations
of motion in the rotating frame \cite{szebehely1967theory}:
\begin{align}
\begin{aligned}
    \dot{\bm{r}} &= \bm{v}, \\
    \dot{\bm{v}}
    &=
    -\frac{\mu_1(\bm{r}-\bm{r}_1)}
    {\|\bm{r}-\bm{r}_1\|^3}
    -\frac{\mu_2(\bm{r}-\bm{r}_2)}
    {\|\bm{r}-\bm{r}_2\|^3}
    +\omega^2
    \begin{bmatrix}
        r_x\\r_y\\0
    \end{bmatrix}
    +2\omega
    \begin{bmatrix}
        v_y\\-v_x\\0
    \end{bmatrix}
    +\bu,    
\end{aligned}
    \label{eq:cr3bp_v}
\end{align}
where $\bu\in\bbR^3$ is the control acceleration expressed in
the rotating frame. The terms proportional to $\omega^2$ and
$2\omega$ represent the centrifugal and Coriolis accelerations,
respectively. The Earth and Moon occupy the fixed positions
\begin{equation}
    \bm{r}_1=
    \begin{bmatrix}
        -\dfrac{\mu_2 a}{\mu_1+\mu_2}\\0\\0
    \end{bmatrix},
    ~
    \bm{r}_2=
    \begin{bmatrix}
        \dfrac{\mu_1 a}{\mu_1+\mu_2}\\0\\0
    \end{bmatrix}.
\end{equation}
We use $\mu_1=398{,}600~\mathrm{km}^3/\mathrm{s}^2$,
$\mu_2=4{,}902.8~\mathrm{km}^3/\mathrm{s}^2$, and
$a=384{,}400~\mathrm{km}$.
The full state is
$\bx=[\bm{r}\trans,\bm{v}\trans]\trans\in\bbR^6$,
and $\bu$ has units of $\mathrm{km}/\mathrm{s}^2$.

\subsection{Optimal Control Problem Formulation}
\label{subsec:optimal_control_problem}

Given the discretized version of the CR3BP dynamics~\eqref{eq:cr3bp_v}, we seek a control sequence
$U=\{\bu_k\}_{k=0}^{N-1}$ that minimizes quadratic control
effort while transferring the spacecraft from its initial
state to a prescribed terminal position. We enforce the terminal position constraint using an augmented
Lagrangian method~\cite{howell2019altro} with two nested loops.
The inner loop optimizes $U$ for fixed values of the multiplier
$\bm{\lambda}\in\mathbb{R}^3$ and penalty parameter $\rho>0$.
After each inner solve, the outer loop stops if the terminal
position error is below the prescribed tolerance. Otherwise,
it updates $\bm{\lambda}$ when the error decreases sufficiently
and increases $\rho$ when progress is insufficient.
The inner optimization problem is
\begin{equation}
\begin{aligned}
    U^\star(\bm{\lambda},\rho)
    \in \arg\min_U ~
    &\sum_{k=0}^{N-1}\frac12\bu_k^\top R\bu_k
    +\frac12(\bx_N-\bx_f)^\top Q_f(\bx_N-\bx_f)
    +\bm{\lambda}^\top\bm{c}
    +\frac{\rho}{2}\bm{c}^\top\bm{c}\\
    \text{subject to}~
    &\bx_{k+1}=f(\bx_k,\bu_k),
      ~ k=0,\ldots,N-1,\\
    &\bx_0=\bx_I,
\end{aligned}
\label{eq:ocp}
\end{equation}
where $\bm{c}=\bm{r}_N-\bm{r}_f$ is the terminal position
residual, $R\succ0$ weights control effort, and
$Q_f\succeq0$ weights terminal state error. The map $f$
denotes the discrete-time CR3BP dynamics. In this work, only the position components of $Q_f$ have nonzero
weights, and terminal velocity is unconstrained.

We solve the inner problem using a hybrid iLQR/DDP method.
For fixed $\bm{\lambda}$ and $\rho$, the objective can
be written as
\begin{equation}
    J(X,U)
    =\sum_{k=0}^{N-1}\ell(\bx_k,\bu_k)+\ell_f(\bx_N),
\end{equation}
where $X=\{\bx_k\}_{k=0}^{N}$,
\begin{equation}
    \ell(\bx_k,\bu_k)=\frac12\bu_k^\top R\bu_k,
\end{equation}
and
\begin{equation}
    \ell_f(\bx_N)
    =\frac12(\bx_N-\bx_f)^\top Q_f(\bx_N-\bx_f)
    +\bm{\lambda}^\top\bm{c}
    +\frac{\rho}{2}\bm{c}^\top\bm{c}.
\end{equation}
The cost-to-go function at time step $k$ is defined as
\begin{equation}
    V_k(\bx)
    =\min_{\bu_k,\ldots,\bu_{N-1}}
    \left[
        \sum_{j=k}^{N-1}\ell(\bx_j,\bu_j)
        +\ell_f(\bx_N)
    \right],
\end{equation}
subject to the dynamics and $\bx_k=\bx$ initially.
Equivalently, the value function satisfies the Bellman recursion \cite{bertsekas2017dynamic}
\begin{equation}
    V_k(\bx)
    =\min_{\bu}
    \left[\ell(\bx,\bu)+V_{k+1}(f(\bx,\bu))\right]
    =\min_{\bu}Q_k(\bx,\bu),
\end{equation}
with terminal condition $V_N(\bx)=\ell_f(\bx)$.
Consider perturbations $\delta\bx_k$ and $\delta\bu_k$
about the current nominal iterate
$(\bar{\bx}_k,\bar{\bu}_k)$. The second-order approximation
of $Q_k$ is
\begin{equation}
\begin{aligned}
    Q_k(\bar{\bx}_k+\delta\bx_k,
         \bar{\bu}_k+\delta\bu_k)~&\approx
    Q_k(\bar{\bx}_k,\bar{\bu}_k)
    +Q_{x,k}^\top\delta\bx_k
    +Q_{u,k}^\top\delta\bu_k\\
    &~
    +\frac12\delta\bx_k^\top Q_{xx,k}\delta\bx_k
    +\frac12\delta\bu_k^\top Q_{uu,k}\delta\bu_k
    +\delta\bu_k^\top Q_{ux,k}\delta\bx_k.
\end{aligned}
\label{eq:q_function_expansion}
\end{equation}
Let $b_{k+1}$ and $A_{k+1}$ denote the gradient and Hessian
of the local value-function approximation at the nominal
next state. The unregularized DDP coefficients are \cite{Mayne1966ASG,7989086}
\begin{align}
    Q_{x,k}
    &=\ell_{x,k}+f_x^\top b_{k+1},\\
    Q_{u,k}
    &=\ell_{u,k}+f_u^\top b_{k+1},\\
    Q_{xx,k}
    &=\ell_{xx,k}+f_x^\top A_{k+1}f_x
      +b_{k+1}^\top f_{xx},\\
    Q_{uu,k}
    &=\ell_{uu,k}+f_u^\top A_{k+1}f_u
      +b_{k+1}^\top f_{uu},\\
    Q_{ux,k}
    &=\ell_{ux,k}+f_u^\top A_{k+1}f_x
      +b_{k+1}^\top f_{ux}.
\end{align}
The local value function satisfies
\begin{equation}
    V_k(\bar{\bx}_k+\delta\bx_k)
    = \min_{\delta\bu_k}
    Q_k(\bar{\bx}_k+\delta\bx_k,
        \bar{\bu}_k+\delta\bu_k).
\end{equation}
Using the quadratic approximation in
\eqref{eq:q_function_expansion} and assuming
$Q_{uu,k}\succ0$, the minimizing control perturbation is
\begin{equation}
    \delta\bu_k^\star
    =-Q_{uu,k}^{-1}Q_{ux,k}\delta\bx_k
     -Q_{uu,k}^{-1}Q_{u,k}
    =K_k\delta\bx_k+\bm{j}_k,
\end{equation}
where
\begin{equation}
    K_k=-Q_{uu,k}^{-1}Q_{ux,k},
    ~
    \bm{j}_k=-Q_{uu,k}^{-1}Q_{u,k}.
\label{eq:hybrid_gains}
\end{equation}
Substituting this control law into
\eqref{eq:q_function_expansion} yields
\begin{equation}
    V_k(\bar{\bx}_k+\delta\bx_k)
    \approx
    \frac12\delta\bx_k^\top A_k\delta\bx_k
    +b_k^\top\delta\bx_k+c_k,
\end{equation}
with
\begin{align}
    A_k
    &=Q_{xx,k}+K_k^\top Q_{uu,k}K_k
      +Q_{ux,k}^\top K_k+K_k^\top Q_{ux,k},\\
    b_k
    &=Q_{x,k}+K_k^\top Q_{uu,k}\bm{j}_k
      +Q_{ux,k}^\top\bm{j}_k+K_k^\top Q_{u,k}.
\end{align}
Here, $c_k$ is the scalar constant term in the local
value-function approximation. The quantities $K_k$, $\bm{j}_k$, $A_k$, and $b_k$ are
computed through a backward recursion initialized by
\begin{equation}
    A_N=\ell_{f,xx}(\bar{\bx}_N),
    ~
    b_N=\ell_{f,x}(\bar{\bx}_N).
\end{equation}
Starting from $k=N-1$, the recursion proceeds backward
to $k=0$, yielding a local feedback gain $K_k$ and a
feedforward correction $\bm{j}_k$ at each control time step.

A forward pass then updates the nominal trajectory using
these gains. Starting from $\bx_0^{\mathrm{new}}=\bx_I$,
the candidate control and state sequences are generated by
\begin{align}
    \bu_k^{\mathrm{new}}
    &=\bar{\bu}_k
      +K_k(\bx_k^{\mathrm{new}}-\bar{\bx}_k)
      +\eta\bm{j}_k,\\
    \bx_{k+1}^{\mathrm{new}}
    &=f(\bx_k^{\mathrm{new}},\bu_k^{\mathrm{new}}),
    ~ k=0,\ldots,N-1,\label{eq:hybrid_state}
\end{align}
where $\eta\in(0,1]$ is the line-search step size.
The feedback term accounts for deviations of the new state
trajectory from the nominal iterate, while the feedforward
term provides the control correction computed during the
backward pass. Once accepted, the candidate trajectory
becomes the nominal iterate for the next backward pass.

Similarly, iLQR linearizes the dynamics about the nominal trajectory
\cite{li2004iterative}. This approximation omits the
second-order dynamics terms that DDP retains in
$Q_{xx,k}$, $Q_{uu,k}$, and $Q_{ux,k}$ \cite{7989086}. When the nominal trajectory is sufficiently
close to a local optimum, DDP can achieve quadratic
convergence under suitable assumptions~\cite{murray1984differential,liao1991convergence} because it retains
the dynamics curvature, potentially requiring fewer
iterations than iLQR.
However, the dynamics-curvature terms can also introduce
difficulties in DDP. The matrix $Q_{uu,k}$ must be positive
definite to obtain a unique minimizer of the local quadratic
control  \cite{liao1991convergence}. In iLQR, $\ell_{uu,k}\succ0$ and
$A_{k+1}\succeq0$ imply $Q_{uu,k}\succ0$. In DDP, the
additional curvature contribution can make $Q_{uu,k}$
indefinite, requiring regularization. Repeated adjustment
of the regularization parameter can increase computational
time. Therefore, we use iLQR during the initial optimization
stage when the terminal position error is large and
attempt DDP once this error falls below a prescribed
switching threshold.

\subsection{Discrete-Time Time-Varying Linear Quadratic Regulator}
\label{sec:tvlqr}

Given a locally optimal state and control trajectory
$\bar{X}=\{\bar{\bx}_k\}_{k=0}^{N}$ and
$\bar{U}=\{\bar{\bu}_k\}_{k=0}^{N-1}$
obtained using the hybrid iLQR/DDP solver, the reference
trajectory satisfies
\begin{equation}
    \bar{\bx}_{k+1}=f(\bar{\bx}_k,\bar{\bu}_k).
\end{equation}
To correct deviations from this trajectory, define the
tracking error and control correction as
\begin{equation}
    \bm{e}_k=\bx_k-\bar{\bx}_k,
    ~
    \delta\bu_k=\bu_k-\bar{\bu}_k.
\end{equation}
For the disturbance-free dynamics, the exact
tracking-error dynamics are
\begin{equation}
    \bm{e}_{k+1}
    =
    f(\bar{\bx}_k+\bm{e}_k,\bar{\bu}_k+\delta\bu_k)
    -f(\bar{\bx}_k,\bar{\bu}_k).
\end{equation}
For sufficiently small state and control deviations,
a first-order expansion gives
\begin{equation}
    \bm{e}_{k+1}
    \approx F_{x,k}\bm{e}_k+F_{u,k}\delta\bu_k,
\end{equation}
where
\begin{equation}
    F_{x,k}
    =
    \left.\frac{\partial f}{\partial\bx}\right|_
    {(\bar{\bx}_k,\bar{\bu}_k)},
    ~
    F_{u,k}
    =
    \left.\frac{\partial f}{\partial\bu}\right|_
    {(\bar{\bx}_k,\bar{\bu}_k)}.
\end{equation}
These Jacobians generally vary along the reference
trajectory, yielding a linear time-varying tracking
model. The resulting feedback controller is designed to minimize the quadratic
tracking cost
\begin{equation}
    J_{\mathrm{TV}}
    =
    \frac{1}{2}\sum_{k=0}^{N-1}
    \left(
        \bm{e}_k^\top Q_{\mathrm{LQR}}\bm{e}_k
        +\delta\bu_k^\top R\delta\bu_k
    \right)
    +\frac{1}{2}\bm{e}_N^\top Q_f\bm{e}_N,
    \label{eq:tvlqr_cost}
\end{equation}
where $Q_{\mathrm{LQR}}=Q_{\mathrm{LQR}}^\top\succeq0$, $R=R^\top\succ0$, and
$Q_f=Q_f^\top\succeq0$ penalize state tracking error,
control correction, and terminal tracking error,
respectively. The associated finite-horizon problem is
\begin{equation}
\begin{aligned}
    \min_{\delta\bu_0,\ldots,\delta\bu_{N-1}}
    ~ & J_{\mathrm{TV}}~
    \text{s.t.}~ 
    \bm{e}_{k+1}
    =F_{x,k}\bm{e}_k+F_{u,k}\delta\bu_k,
    ~ \bm{e}_0=\bm{0}.
\end{aligned}
\label{eq:tvlqr_problem}
\end{equation}
The rollout is initialized at the reference initial
state, including both position and velocity.
Acceleration disturbances during propagation
subsequently introduce tracking errors. The feedback
policy is obtained by solving the linear-quadratic
problem for an arbitrary tracking error at each time
step.

The optimal feedback correction for this linearized problem
has the standard TV-LQR form \cite{bertsekas2017dynamic}:
\begin{equation}
    \delta\bu_k^\star=-K_k\bm{e}_k,
\end{equation}
where the gains are computed backward for
$k=N-1,\ldots,0$ using the finite-horizon discrete-time Riccati recursion 
\begin{align}
    K_k
    &=
    \left(R+F_{u,k}^\top P_{k+1}F_{u,k}\right)^{-1}
    F_{u,k}^\top P_{k+1}F_{x,k},
    \label{eq:tvlqr_gain}
    \\
    P_k
    &=
    Q_{\mathrm{LQR}}+F_{x,k}^\top P_{k+1}
    \left(F_{x,k}-F_{u,k}K_k\right),
    ~ P_N=Q_f.
    \label{eq:tvlqr_riccati}
\end{align}
The resulting control applied to the nonlinear
spacecraft dynamics is
\begin{equation}
    \bu_k
    =
    \bar{\bu}_k-K_k(\bx_k-\bar{\bx}_k).
    \label{eq:tvlqr_control}
\end{equation}
This feedback law corrects deviations from the
optimized reference trajectory while penalizing
the required control effort.

\subsection{Conformal Prediction}
\label{sec:conformal}

Conformal prediction is a statistical framework that
uses a finite calibration dataset to construct
prediction sets with marginal coverage guarantees
without requiring knowledge of the underlying data
distribution~\cite{2022_Vovk_CP-book,2008_Shafer_CP-tutorial,angelopoulos2022gentleintroductionconformalprediction}. These guarantees hold when the
calibration and test samples are exchangeable,
meaning that reordering the samples preserves their
joint probability distribution.

Given a dataset of input--output pairs, we divide
the data into a training set and a separate calibration
set. The training set is used to obtain a prediction
model $\hat{\phi}$, which is fixed before calibration.
Let $\{(x_i,y_i)\}_{i=1}^{N_{\mathrm{cal}}}$ denote
the calibration samples. A nonconformity score measures
the discrepancy between the model prediction and the
observed output. For example, a prediction-error score is
\begin{equation}
    S_i=\lVert\hat{\phi}(x_i)-y_i\rVert_2,
    ~ i=1,\ldots,N_{\mathrm{cal}}.
\end{equation}
Larger scores indicate greater prediction errors.
More generally, the scoring function can be chosen
to measure the discrepancy relevant to the application,
provided it is fixed independently of the calibration
data. Then for a prescribed miscoverage probability $\delta\in(0,1)$,
we compute the conformal calibration threshold as follows 
\begin{equation}
    k_\delta
    =
    \left\lceil
    (N_{\mathrm{cal}}+1)(1-\delta)
    \right\rceil,
    ~
    Q=S_{(k_\delta)},
    \label{eq:conformal_quantile}
\end{equation}
where $S_{(k)}$ denotes the $k$th smallest calibration
score, with the convention
$S_{(N_{\mathrm{cal}}+1)}=+\infty$.
If the calibration and test scores are exchangeable conditional
on the training data, the following coverage bound holds~\cite{2022_Vovk_CP-book,2008_Shafer_CP-tutorial,angelopoulos2022gentleintroductionconformalprediction}
\begin{equation}
    \mathbb{P}\left(S_{\mathrm{new}}\le Q\right)
    \ge 1-\delta.
    \label{eq:conformal_score_coverage}
\end{equation}
For the prediction-error score above,
the prediction set is defined as
\begin{equation}
    \mathcal{C}(x)
    =
    \left\{
    y:\|\hat{\phi}(x)-y\|_2\le Q
    \right\},
\end{equation}
which satisfies
\begin{equation}
    \mathbb{P}\left(
    y_{\mathrm{new}}\in\mathcal{C}(x_{\mathrm{new}})
    \right)
    \ge 1-\delta.
    \label{eq:conformal_prediction_coverage}
\end{equation}
The coverage probability is taken over the calibration set and
a new test sample. 
Unlike conventional conformal prediction that directly 
calibrates prediction errors, its dynamics-aware variants
quantify violations of stability, safety, or contraction conditions
to bound the propagation of errors over time in closed loop
\cite{Hsu_2025,wei2025conformal}.
This approach has also been explored further for discrete-time
nonlinear systems subject to stochastic disturbances~\cite{d2026statistical}. Following these approaches, in our analysis, the score $S_i$ is defined as the maximum discrete-time contraction residual along trajectory $i$.
This way, if the score of a new trajectory is at most $Q$, then its
residual is at most $Q$ at every time step.

\section{Technical Contributions}
\label{sec:methods}
\subsection{Conformal Contraction Analysis for Certified Trajectory Tracking}
\label{subsubsec:trajectory_error_bound}

Using contraction analysis and conformal prediction, we derive a probabilistic upper bound on the tracking error
between the transformer-generated trajectory and the optimal
reference trajectory. Using calibration trajectories, we
construct bounds $B_0,\ldots,B_N$ such that, with probability
at least $1-\delta$, the weighted tracking error of a new
trajectory satisfies $W_k\leq B_k$ at every time step
$k=0,\ldots,N$.

Let $f$ denote the discrete-time dynamics obtained using
fourth-order Runge--Kutta integration with a fixed time step as in~\eqref{eq:ocp}. The optimized
reference state and control sequences,
$\{\bar{\bx}_k\}_{k=0}^{N}$ and
$\{\bar{\bu}_k\}_{k=0}^{N-1}$, satisfy
\begin{equation}
    \bar{\bx}_{k+1}
    = f(\bar{\bx}_k,\bar{\bu}_k),
    ~ k=0,\ldots,N-1.
    \label{eq:optimal_reference_dynamics}
\end{equation}
The trained contractive transformer $\pi_{\theta}$ to be discussed in Section~\ref{subsec:transformer} generates the closed-loop
rollout
\begin{equation}
    \bx_{k+1}
    = f\bigl(\bx_k,\pi_\theta(\mathcal{H}_k)\bigr),
    ~ k=0,\ldots,N-1.
    \label{eq:transformer_rollout_dynamics}
\end{equation}
where $\mathcal{H}_k$ contains the state history and conditioning
information supplied to the transformer.

Let $\{\bar{\bx}_k\}_{k=0}^{N}$ and $\{\bx_k\}_{k=0}^{N}$
denote the optimized reference and policy-generated state
sequences, respectively. Define the tracking error
\begin{equation}
    \bm{e}_k = \bx_k-\bar{\bx}_k,
    ~ k=0,\ldots,N.
\end{equation}
Let $\{M_k\}_{k=0}^{N}$ be a sequence of symmetric
positive-definite matrices satisfying $M_k=M_k^\top\succ0$
for all $k=0,\ldots,N$, and define the weighted tracking error
\begin{equation}
    W_k
    = \|\bm{e}_k\|_{M_k}
    = \sqrt{\bm{e}_k^\top M_k\bm{e}_k}.
    \label{eq:weighted_tracking_error}
\end{equation}
For a prescribed trajectory contraction factor $\alpha\in(0,1)$,
define the residual
\begin{equation}
    \rho_k
    = \max\{0,W_{k+1}-\alpha W_k\},
    ~ k=0,\ldots,N-1.
    \label{eq:contraction_residual}
\end{equation}

Before calibration, we fix the trained policy, the contraction factor $\alpha$, and the parameters used to construct $M_k$. We then score every calibration and test trajectory in the
same way, computing $M_k$ from each trajectory's own reference.
The calibration scores determine the threshold $Q$ used in the
tracking-error bound. With this setup, we get the following theorem.

\begin{theorem}
\label{thm:discrete_trajectory_error_bound}

Suppose that the $N_{\mathrm{cal}}$ calibration trajectories and a new test
trajectory are exchangeable and that every rollout is well
defined over the prescribed horizon.
For each calibration trajectory, define
\begin{equation}
    S_i = \max_{0\leq k<N}\rho_k^{(i)},
    ~ i=1,\ldots,N_{\mathrm{cal}}.
    \label{eq:trajectory_residual_score}
\end{equation}
Given a miscoverage level $\delta\in(0,1)$, let
\begin{equation}
    k_\delta = \left\lceil(1-\delta)(N_{\mathrm{cal}}+1)\right\rceil,
    ~
    Q = S_{(k_\delta)},
    \label{eq:conformal_residual_quantile}
\end{equation}
where $S_{(q)}$ denotes the $q$th smallest calibration score,
with the convention $S_{(N_{\mathrm{cal}}+1)}=+\infty$.
For the new test trajectory, set $B_0=W_0$ and define
\begin{equation}
    B_k = \alpha^k W_0
    +Q\frac{1-\alpha^k}{1-\alpha},
    ~ k=1,\ldots,N.
    \label{eq:trajectory_error_envelope}
\end{equation}
Then
\begin{equation}
    \mathbb{P}\left\{
        W_k\leq B_k
        ~ \forall k\in\{1,\ldots,N\}
    \right\}
    \geq 1-\delta.
    \label{eq:weighted_error_guarantee}
\end{equation}

Furthermore, let
\begin{equation}
    A_{\mathrm{pos}}
    = \begin{bmatrix}I_3 & 0_{3\times3}\end{bmatrix},
    ~
    \bm{e}_{\mathrm{pos},k}
    = A_{\mathrm{pos}}\bm{e}_k.
\end{equation}
The position error $\bm{e}_{\mathrm{pos},k}$ is expressed in the
same coordinates as the position components of $\bm{e}_k$.
Define the projection factor
\begin{equation}
    \Pi_k
    = \|A_{\mathrm{pos}}M_k^{-1/2}\|_2
    = \sqrt{\lambda_{\max}\left(
        A_{\mathrm{pos}}M_k^{-1}A_{\mathrm{pos}}^\top
    \right)}.
    \label{eq:position_projection_factor}
\end{equation}
The position tracking error satisfies
\begin{equation}
    \mathbb{P}\left\{
        \|\bm{e}_{\mathrm{pos},k}\|_2
        \leq \Pi_k B_k
        ~ \forall k\in\{1,\ldots,N\}
    \right\}
    \geq 1-\delta.
    \label{eq:position_error_guarantee}
\end{equation}
Both bounds hold on the same event of probability at least
$1-\delta$. The probability is marginal over the calibration
trajectories and the new test trajectory.
\end{theorem}

\begin{proof}
By \eqref{eq:contraction_residual}, we have
\begin{equation}
    W_{k+1}\leq\alpha W_k+\rho_k.
    \label{eq:one_step_error_bound}
\end{equation}
Applying this inequality recursively gives
\begin{equation}
    W_k
    \leq \alpha^k W_0
    +\sum_{i=0}^{k-1}\alpha^{k-1-i}\rho_i,
    ~ k=1,\ldots,N.
    \label{eq:unrolled_error_bound}
\end{equation}

\textit{\textbf{Conformal coverage.}}
Since the trajectories are exchangeable and the scoring
procedure is fixed and applied identically, the scores
$S_1,\ldots,S_{N_{\mathrm{cal}}},S_{\mathrm{new}}$ are exchangeable, where
\begin{equation}
    S_{\mathrm{new}}
    = \max_{0\leq k<N}\rho_k.
\end{equation}
The split-conformal order-statistic guarantee in Section~\ref{sec:conformal} gives
\begin{equation}
    \mathbb{P}(\mathcal{E})\geq1-\delta,
    ~
    \mathcal{E}=\{S_{\mathrm{new}}\leq Q\}.
    \label{eq:conformal_coverage_event}
\end{equation}
On $\mathcal{E}$, every residual satisfies
$\rho_i\leq Q$ for $i=0,\ldots,N-1$.
For finite $Q$, substituting into
\eqref{eq:unrolled_error_bound} yields
\begin{equation}
    W_k
    \leq \alpha^k W_0
         + Q\sum_{i=0}^{k-1}\alpha^{k-1-i}
    = \alpha^k W_0
      + Q\frac{1-\alpha^k}{1-\alpha}
    = B_k.
    \label{eq:metric_error_bound}
\end{equation}
This inequality holds simultaneously for every
$k=1,\ldots,N$ on $\mathcal{E}$.
Equation~\eqref{eq:weighted_error_guarantee} follows from
\eqref{eq:conformal_coverage_event}.
If $Q=+\infty$, the conclusion holds trivially.

\textit{\textbf{Position error bound.}}
Since $M_k$ is symmetric positive definite, its symmetric
square root and inverse square root exist. Therefore,
\begin{equation}
    \|\bm{e}_{\mathrm{pos},k}\|_2
    = \|A_{\mathrm{pos}}\bm{e}_k\|_2
    = \|A_{\mathrm{pos}}M_k^{-1/2}M_k^{1/2}\bm{e}_k\|_2
    \leq \|A_{\mathrm{pos}}M_k^{-1/2}\|_2
         \|M_k^{1/2}\bm{e}_k\|_2
    = \Pi_k W_k.
    \label{eq:position_metric_inequality}
\end{equation}
Here, the matrix norm is the induced Euclidean norm, which yields
\begin{equation}
    \|A_{\mathrm{pos}}M_k^{-1/2}\|_2^2
    =
    \lambda_{\max}\left(
        A_{\mathrm{pos}}M_k^{-1}A_{\mathrm{pos}}^\top
    \right).
\end{equation}
Combining \eqref{eq:position_metric_inequality} with
$W_k\leq B_k$ on $\mathcal{E}$ gives
\begin{equation}
    \|\bm{e}_{\mathrm{pos},k}\|_2\leq\Pi_k B_k,
    ~ k=1,\ldots,N.
    \label{eq:position_error_bound}
\end{equation}
Thus, the position bound holds on the same event
$\mathcal{E}$, proving \eqref{eq:position_error_guarantee}.
\end{proof}

Calibrating a single threshold $Q$ on the maximum residual
of each trajectory yields a tracking-error bound for the entire
horizon. With probability at least $1-\delta$, the metric-weighted
state error $W_k$ of a new trajectory stays within $B_k$ and its
Euclidean position tracking error $\|\bm{e}_{\mathrm{pos},k}\|_2$
stays within $\Pi_k B_k$ simultaneously at every time step.

\subsection{Contractive Transformer Architecture and Training}
\label{subsec:transformer}
We now introduce the \emph{contractive transformer}, whose training is designed to reduce the contraction residual in~\eqref{eq:contraction_residual}.
It serves as the policy $\pi_\theta$ in~\eqref{eq:transformer_rollout_dynamics}, for which Theorem~\ref{thm:discrete_trajectory_error_bound} establishes formal tracking error bounds.
Importantly, unlike conventional reference-tracking guidance and control methods, our transformer admits such robustness guarantees \emph{without requiring the reference trajectory as an input at inference}, as illustrated in Fig.~\ref{fig:approach_overview}.
\subsubsection{Optimal Trajectory Generation Using Hybrid iLQR/DDP}
\label{subsubsec:trajectory_generation}

To construct the reference dataset, we generate Earth--Moon
transfer problems by uniformly sampling initial and terminal
positions within two circular disks in the rotating barycentric
frame. Both disks have a radius of $r_{\mathrm{s}}=200{,}000$~km
and lie in planes perpendicular to the $x$-axis:
\begin{align}
    r_{x,0} &= 319{,}425~\mathrm{km},
    ~r_{y,0}^2+r_{z,0}^2 \le r_{\mathrm{s}}^2,\\
    r_{x,f} &= 10{,}000~\mathrm{km},~r_{y,f}^2+r_{z,f}^2 \le r_{\mathrm{s}}^2.
\end{align}
The initial velocity is fixed at zero in the rotating frame, while the terminal velocity is unconstrained and unpenalized.

The continuous-time CR3BP dynamics are discretized using
a fourth-order Runge--Kutta integrator with 500 states
and 499 controls. The time step is
$\Delta t=1{,}045$~s, corresponding to a transfer
duration of approximately $6.04$ days.
To improve numerical conditioning, the optimization problem
is nondimensionalized using
\begin{equation}
    L_{\mathrm{scale}}=3a,
    ~
    T_{\mathrm{scale}}
    =3\sqrt{\frac{L_{\mathrm{scale}}^3}{\mu_1+\mu_2}},
\end{equation}
\begin{equation}
    V_{\mathrm{scale}}
    =\frac{L_{\mathrm{scale}}}{T_{\mathrm{scale}}},
    ~
    U_{\mathrm{scale}}
    =\frac{L_{\mathrm{scale}}}{T_{\mathrm{scale}}^2},
\end{equation}
where $a=384{,}400$ km is the Earth--Moon separation.
Positions, time, velocities, and control accelerations are
divided by their corresponding scales before optimization.
In these nondimensional coordinates, the terminal-state and control-effort weights in \eqref{eq:ocp} are
\begin{equation}
    Q_{f,\mathrm{s}}
    =\operatorname{diag}(450,450,450,0,0,0),
    ~
    R_{\mathrm{s}}
    =1.524\times10^{-10}I_3.
\end{equation}

Each transfer problem is initialized using a parabolic
arc connecting the sampled initial and terminal positions,
with an arc height of $0.3\|\bm{r}_f-\bm{r}_0\|_2$.
Initial velocity guesses are obtained by finite differences
along the arc, and the initial control sequence is set
to zero.
The hybrid solver uses iLQR when the terminal position
error is at least $5{,}000$ km and attempts DDP below this
threshold to incorporate second-order dynamics information.
If the DDP backward pass fails or no acceptable forward
step is found, the solver falls back to iLQR.
For dataset generation, the solver permits up to
25 augmented-Lagrangian outer iterations, each with
at most 50 hybrid iLQR/DDP inner iterations, and uses
a terminal position tolerance of $1$ m.

The resulting trajectories and controls are converted back
to physical units. Each control sequence is then reintegrated
using the nonlinear CR3BP dynamics and RK4 to evaluate
its terminal position error. A solution is retained only
if this error is less than $1$ m and its total velocity
increment satisfies $\Delta V<1.9$ km/s.

\begin{figure}[htbp]
    \centering
    \begin{subfigure}{0.24\textwidth}
        \centering
        \includegraphics[width=\linewidth]{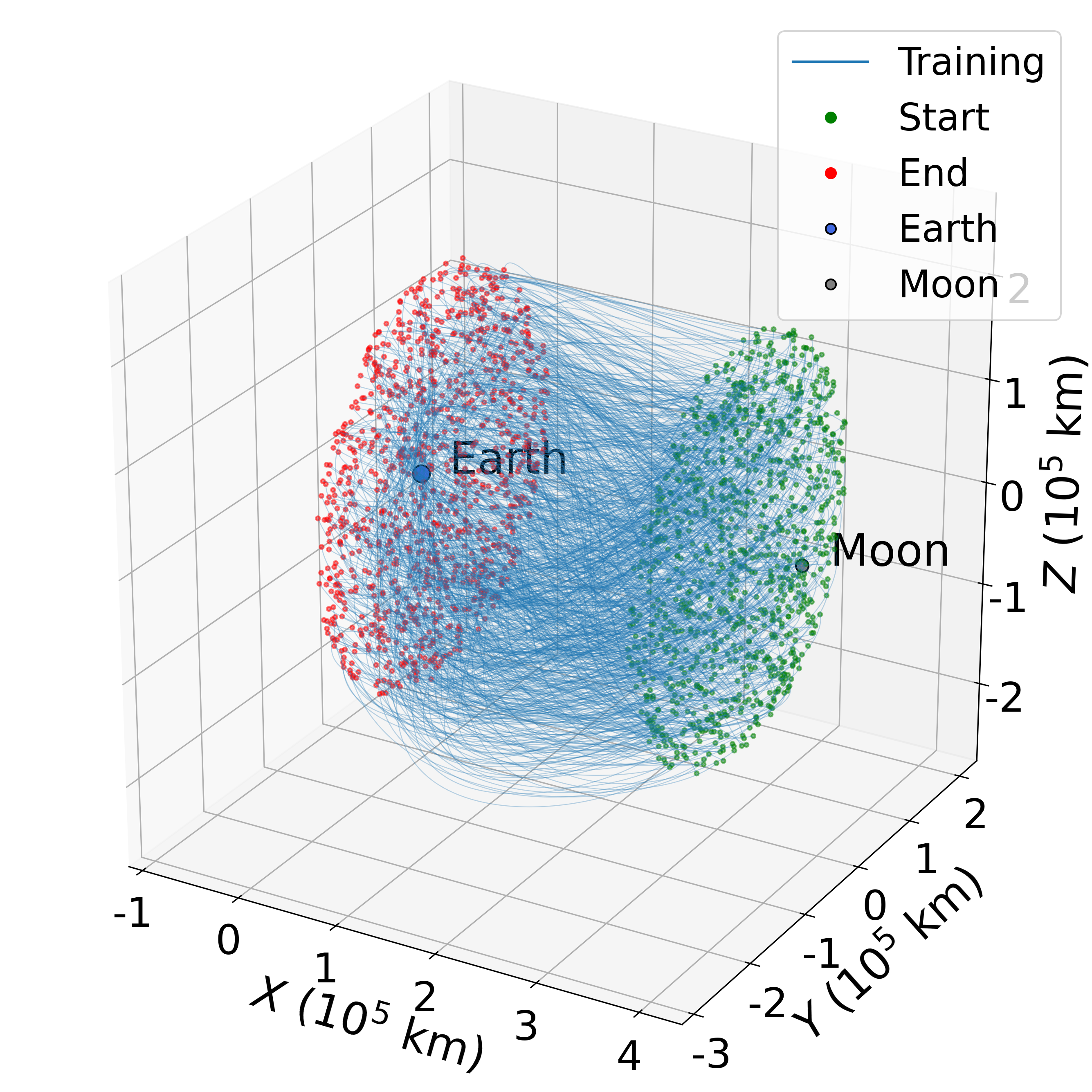}
        \caption{Training}
    \end{subfigure}
    \hfill
    \begin{subfigure}{0.24\textwidth}
        \centering
        \includegraphics[width=\linewidth]{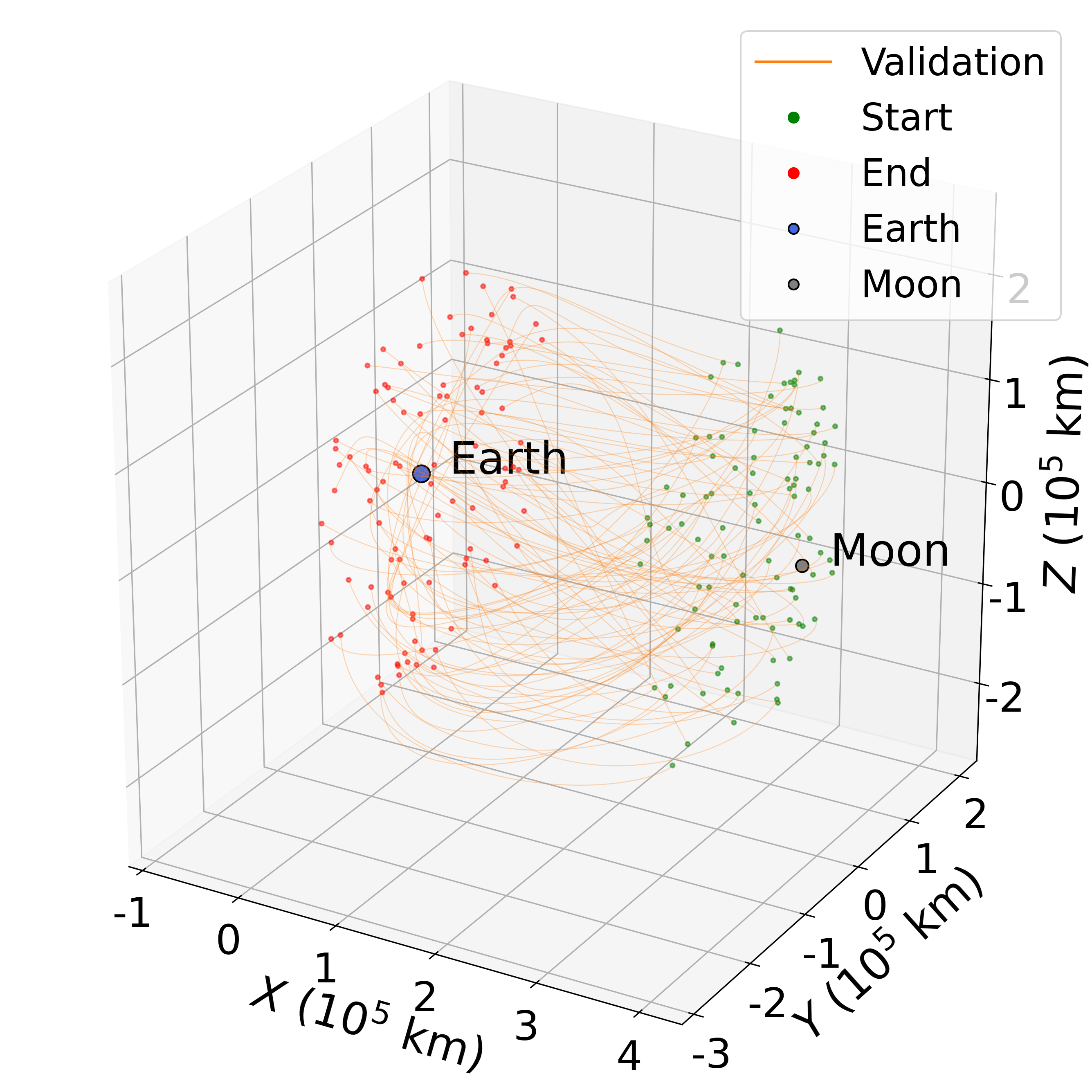}
        \caption{Validation}
    \end{subfigure}
    \hfill
    \begin{subfigure}{0.24\textwidth}
        \centering
        \includegraphics[width=\linewidth]{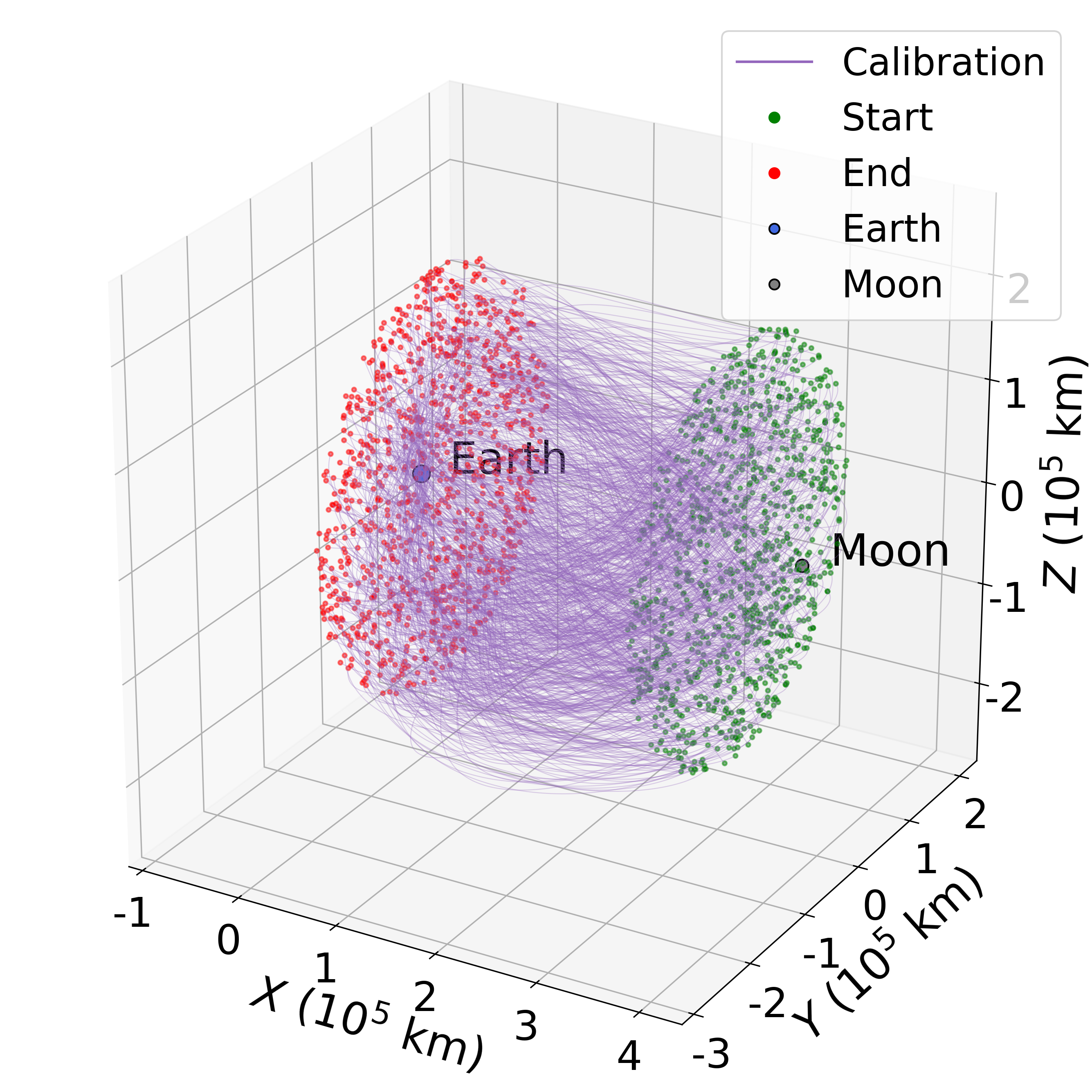}
        \caption{Calibration}
    \end{subfigure}
    \hfill
    \begin{subfigure}{0.24\textwidth}
        \centering
        \includegraphics[width=\linewidth]{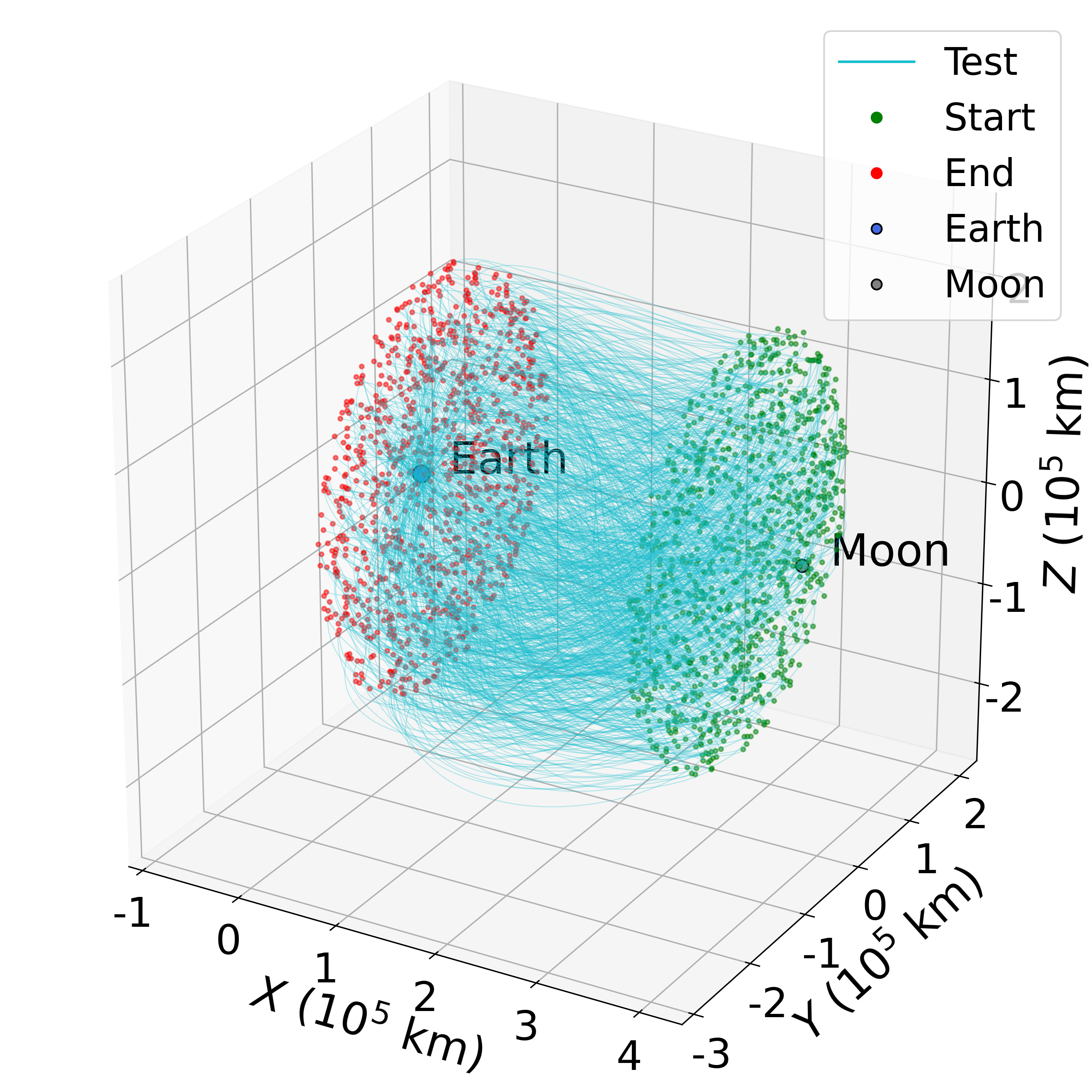}
        \caption{Test}
    \end{subfigure}

    \caption{Reference trajectories in the Earth--Moon rotating barycentric frame for (a) training (1,000 trajectories), (b) validation (100 trajectories), (c) tuning and conformal calibration (1,000 trajectories), and (d) testing (1,000 trajectories).}
    \label{fig:trajectory_datasets}
\end{figure}

The experiments use 3,100 retained reference
trajectories: 1,000 for training, 100 for validation,
1,000 for tuning and conformal calibration, and 1,000 for testing.
Across all four sets, the mean $\Delta V$ is
$1.170$ km/s with a standard deviation of
$0.342$ km/s. The mean and maximum terminal position
errors are $0.042$ m and $0.989$ m, respectively.
Each retained solution consists of a reference state
sequence $\bar{X}=\{\bar{\bx}_k\}_{k=0}^{N}$ and control
sequence $\bar{U}=\{\bar{\bu}_k\}_{k=0}^{N-1}$.

\subsubsection{TV-LQR Feedback Gain Computation}
\label{subsubsec:tvlqr_gains}

For each locally optimal reference trajectory, we compute
discrete-time TV-LQR feedback gains for contractive transformer
training. The discrete dynamics are linearized along the
reference state and control sequences using the Jacobians
of the RK4 transition map. The weighting matrices in the TV-LQR cost~\eqref{eq:tvlqr_cost}, expressed for states and controls in physical units, are
\begin{equation}
    Q_{\mathrm{LQR}}=
    \operatorname{diag}\left(
    \frac{50}{a^2}I_3,\,
    \frac{5}{(a\omega)^2}I_3
    \right),
    ~
    R=\frac{0.1}{(a\omega^2)^2}I_3,
    ~
    Q_f=50Q_{\mathrm{LQR}},
\end{equation}
where $a$ is the Earth--Moon separation distance and $\omega$ is
the mean motion. The gains are computed backward in time
using the Riccati recursion in
\eqref{eq:tvlqr_gain}--\eqref{eq:tvlqr_riccati},
starting from the terminal condition $P_N=Q_f$.
This produces a feedback gain $K_k\in\mathbb{R}^{3\times6}$
at each control step. The resulting gain sequence is
stored alongside each reference trajectory and used
to calculate feedback-control targets during training.

\begin{figure}[t]
    \centering
    \includegraphics[width=\linewidth]
    {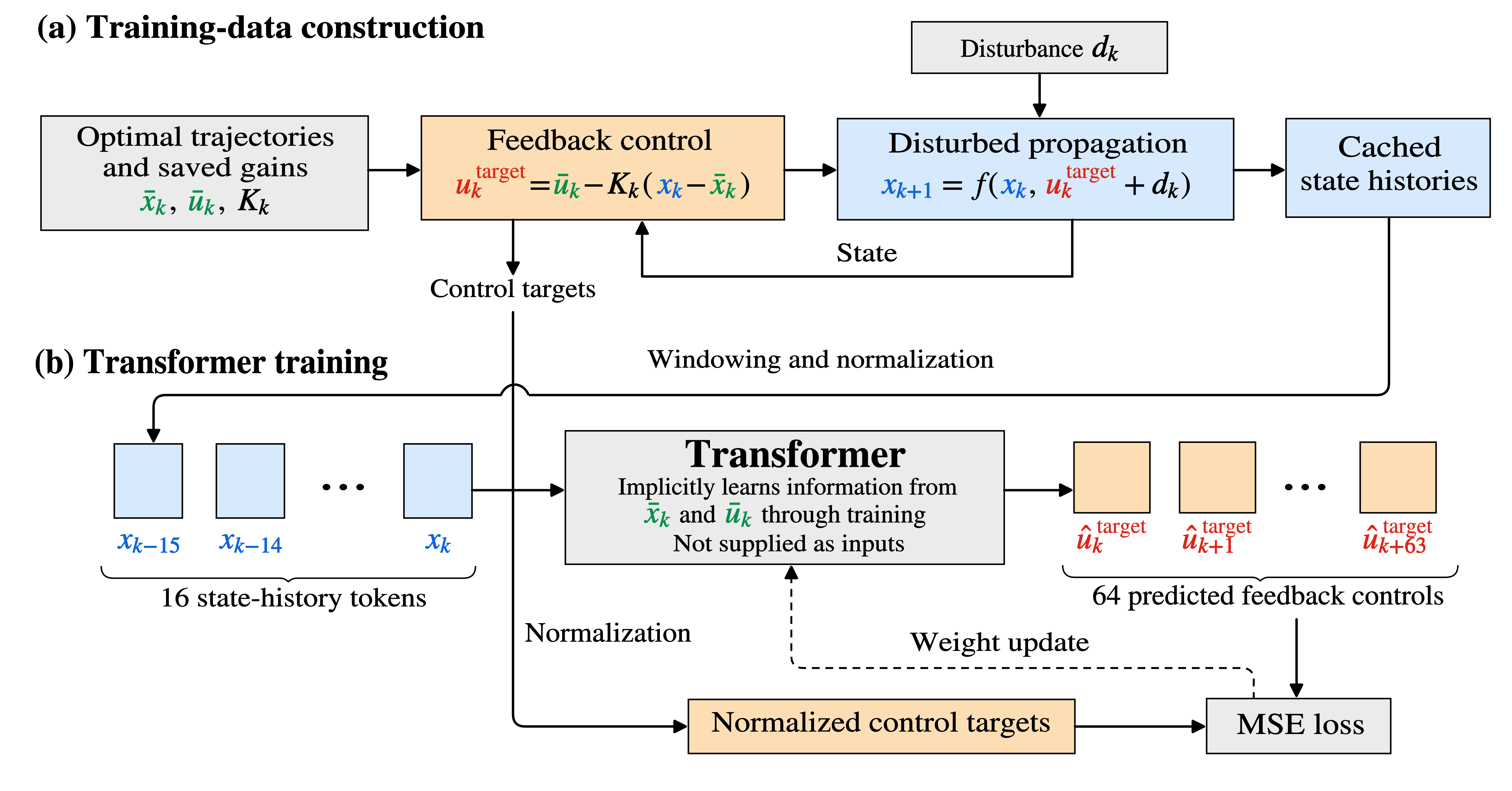}
    \caption{Contractive transformer training framework. Panel (a) shows how disturbed trajectories are generated using reference controls and precomputed TV-LQR gains. Panel (b) shows how state histories and feedback-corrected control targets are used to train the transformer.}
    \label{fig:feedback_training}
\end{figure}

\subsubsection{Transformer Architecture and Training}

The contractive transformer is trained to predict a sequence
of control inputs from a finite history of spacecraft states,
the reference terminal state, and the remaining transfer time.
During training, target control inputs are constructed
by adding TV-LQR feedback corrections to the reference
control inputs. Figure~\ref{fig:feedback_training}
illustrates the training-data construction and
transformer training procedure. Each input token is a 13-dimensional feature vector:
\begin{equation}
    \bm{z}_k
    =
    \begin{bmatrix}
        \Delta\bm{r}_k^\top &
        \Delta\bm{v}_k^\top &
        \bm{r}_f^\top &
        \bm{v}_f^\top &
        \tau_k
    \end{bmatrix}^\top
    \in\mathbb{R}^{13},
\end{equation}
where $\Delta\bm{r}_k=\bm{r}_k-\bm{r}_f$ and
$\Delta\bm{v}_k=\bm{v}_k-\bm{v}_f$ denote the position
and velocity relative to the reference terminal state,
and $\tau_k$ is the normalized remaining transfer time defined in \eqref{eq:remaining_step_feature}. The transformer takes the terminal position~$\bm{r}_f$ and
velocity~$\bm{v}_f$ as inputs without requiring the full
reference trajectory. Each position and velocity component is standardized as in~\eqref{eq:training_standardization}, using its mean and standard deviation computed from the training set.
Using a context window of 16 consecutive normalized
input tokens, the transformer predicts the next 64
control inputs, including feedback corrections. For evaluation, we use the terminal state of each optimized
reference trajectory as the target for the corresponding rollout.
We then compare the predicted and reference trajectories at each
time step.

To construct feedback-control training examples, we generate
50 disturbed rollouts for each optimized reference trajectory
in the training set. Each rollout begins at the reference
initial state, $\bx_0=\bar{\bx}_0$. At each time step $k$,
the target control is computed as
\begin{equation}
    \bu_k^{\mathrm{target}}
    =
    \bar{\bu}_k-K_k(\bx_k-\bar{\bx}_k),
    \label{eq:feedback_training_target}
\end{equation}
where $K_k$ is the TV-LQR feedback gain computed along the
optimized reference trajectory using \eqref{eq:tvlqr_gain}.
An independent Gaussian acceleration disturbance is sampled
at each time step:
\begin{equation}
    \bm{d}_k\sim\mathcal{N}(\bm{0},\sigma_u^2I_3),
    ~
    \sigma_u=5\times10^{-7}~\mathrm{km/s^2}.
    \label{eq:training_disturbance}
\end{equation}
The next state is obtained by propagating the nonlinear
CR3BP dynamics using RK4:
\begin{equation}
    \bx_{k+1}
    =
    f\!\left(\bx_k,\bu_k^{\mathrm{target}}+\bm{d}_k\right).
    \label{eq:disturbed_training_rollout}
\end{equation}
The disturbance is applied during propagation but excluded
from the target control. The disturbed state trajectories
are generated once and cached for reuse across epochs.
Target controls are computed from the cached states,
reference controls, and stored feedback gains when training
examples are retrieved. The same procedure generates
50 disturbed rollouts per reference trajectory in the
validation set.

The 16 input tokens are mapped to 192-dimensional embeddings
and concatenated with 64 learnable query tokens.
Sinusoidal positional encodings are added to the combined
sequence of 80 tokens. This sequence is processed by 6 transformer encoder layers, each with 8 attention heads, a feedforward dimension of 384, and a dropout rate of 0.1.
The output representations corresponding to the 64 query
tokens are mapped through a linear projection to
three-dimensional control inputs.

Before training, the position and velocity features and
target controls are standardized componentwise:
\begin{equation}
    \tilde{z}
    =
    \frac{z-\mu_z}{\sigma_z+\varepsilon},
    ~
    \varepsilon=10^{-8},
    \label{eq:training_standardization}
\end{equation}
where $\mu_z$ and $\sigma_z$ are the corresponding mean
and standard deviation computed from the undisturbed
reference training dataset. In particular, the control
normalization statistics are computed from the reference
controls and applied to the feedback-control targets.
The remaining-step feature is defined as
\begin{equation}
    \tau_k=\frac{N_{\mathrm{state}}-k}{N_{\mathrm{state}}},
    \label{eq:remaining_step_feature}
\end{equation}
where $N_{\mathrm{state}}=500$ is the number of state samples.
The same normalization statistics are used during
validation and inference.

Training examples are extracted using overlapping windows
with a stride of one time step. Each example consists of
16 consecutive input tokens and the next 64 target control
inputs, beginning with the control applied at the final
state in the input context.
The training objective is the mean-squared error between
the normalized predicted and target controls:
\begin{equation}
    \mathcal{L}_{\mathrm{imit}}
    =
    \frac{1}{3BH}
    \sum_{b=1}^{B}
    \sum_{h=0}^{H-1}
    \left\|
    \hat{\bu}_{b,h}
    -
    \bu_{b,h}^{\mathrm{target}}
    \right\|_2^2,
    \label{eq:control_imitation_loss}
\end{equation}
where $\hat{\bu}_{b,h}$ and $\bu_{b,h}^{\mathrm{target}}$
denote the normalized predicted and target control inputs,
respectively, $B$ is the batch size, and $H=64$ is the
prediction horizon.

The model is trained for 100 epochs using the AdamW
optimizer~\cite{loshchilov2019decoupled} with a learning rate of $3\times10^{-4}$,
a weight decay of $10^{-4}$, and a batch size of 128.
At the beginning of each epoch, training windows from
all training trajectories are randomly reordered and
grouped into batches, while preserving the temporal
order within each window.
At the end of each epoch, the model is evaluated on
the held-out validation trajectories. The model parameters
yielding the lowest validation loss are retained for
subsequent evaluation.

\subsubsection{Closed-Loop Trajectory Generation}
\label{subsubsec:closed_loop}

During inference, the trained model predicts a sequence
of control inputs from the spacecraft's relative state
history, the reference terminal state, and the remaining
transfer time. For the present evaluation, the terminal velocity is supplied from the optimized reference trajectory, while the total time of flight is fixed.

Starting from the initial state $\bx_0$, the context
window is initialized by repeating $\bx_0$ to construct
16 input tokens. The inputs are normalized using the same componentwise means and standard deviations as during training, as described in \eqref{eq:training_standardization}. The transformer then predicts the next 64
control inputs, which are converted back to physical units.
Only the first predicted control is applied to propagate
the nonlinear CR3BP dynamics by one time step using RK4.
This allows the newly obtained spacecraft state to be
fed back to the transformer at every time step, so that
subsequent control predictions incorporate the latest
state history.
The newly generated state is incorporated into the context
window, and the remaining transfer time is updated before
the next prediction. Until 16 states are available, the context is padded
with the initial state and its corresponding remaining
transfer time. Each generated state is paired with its
own remaining transfer time. Thereafter, only the latest
16 states and their corresponding time inputs are retained. This prediction
and propagation procedure is repeated until the prescribed
transfer time is reached, yielding the complete state
trajectory and applied control sequence.

To reiterate, by Theorem~\ref{thm:discrete_trajectory_error_bound}, the resulting closed-loop trajectory satisfies the derived tracking error bounds simultaneously at all time steps with at least a prescribed probability under exchangeability.

\section{Results and Discussion}
\label{sec:results}

\subsection{Transformer Prediction Performance}

We evaluate the prediction performance of the proposed contractive transformer against a baseline transformer trained on the same optimal state and control trajectories without feedback corrections. Both models are evaluated on the same 1,000 problems from the held-out test set. For each problem,
the initial and desired final conditions are provided, and the predicted
controls are applied through numerical propagation of the dynamics.
No additional acceleration disturbances are introduced during evaluation.

\begin{figure}[!htbp]
    \centering
    \begin{subfigure}{0.40\textwidth}
        \centering
        \includegraphics[width=\linewidth]{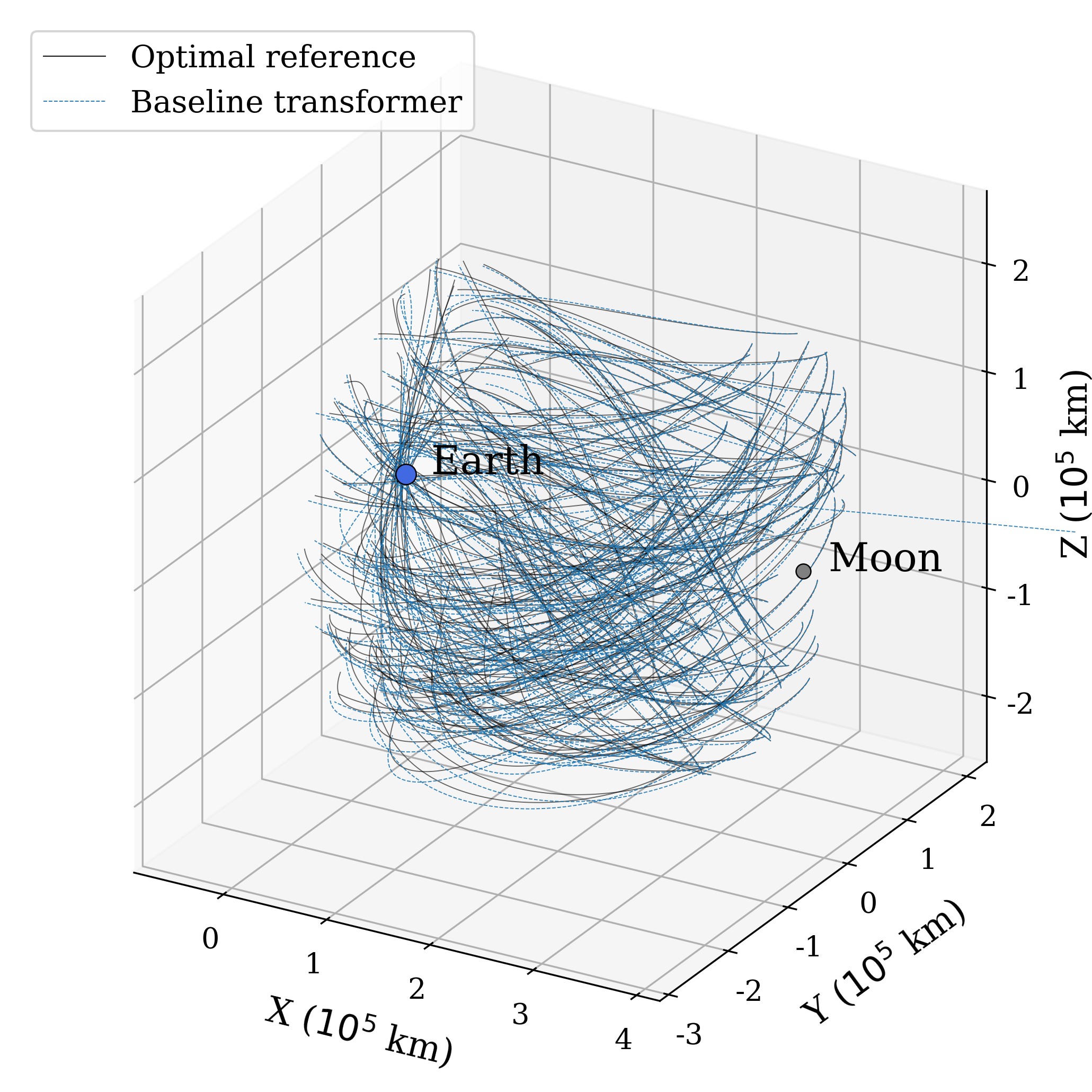}
        \caption{Baseline transformer}
        \label{fig:overview_baseline}
    \end{subfigure}
    \hspace{0.02\textwidth}
    \begin{subfigure}{0.40\textwidth}
        \centering
        \includegraphics[width=\linewidth]{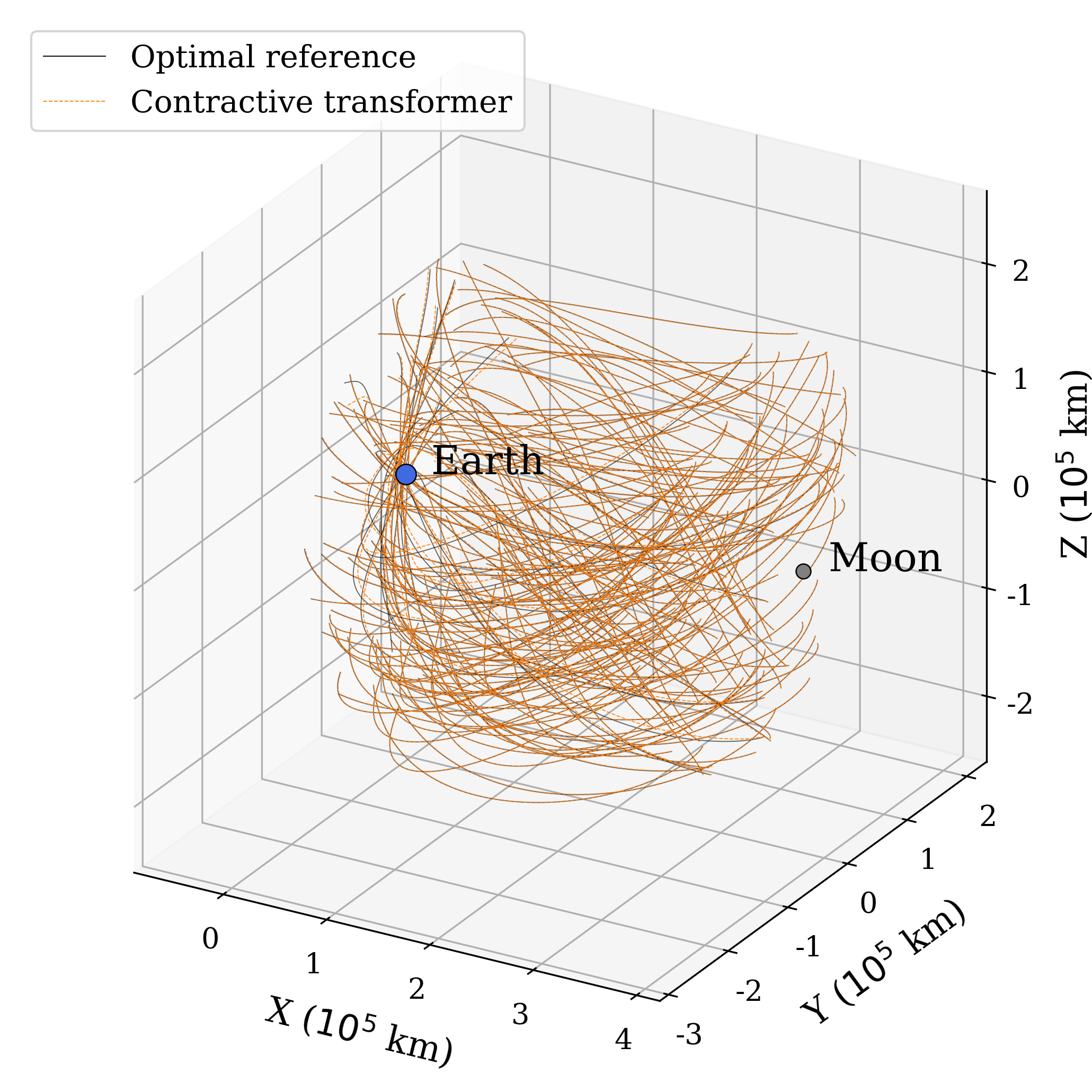}
        \caption{Contractive transformer}
        \label{fig:overview_feedback}
    \end{subfigure}
    \caption{Predicted trajectories from (a) the baseline transformer
and (b) the contractive transformer, together with their corresponding
optimal references, for the same 150 held-out test cases in the
Earth--Moon rotating barycentric frame.}
    \label{fig:trajectory_overview}
\end{figure}

Figure~\ref{fig:trajectory_overview} compares the trajectories generated
by each model with their corresponding optimal references for the same
150 test cases. Both panels use a common viewing angle and identical
axis limits. The contractive transformer's predictions closely follow the optimal references, with most predicted trajectories lying on or close to their corresponding optimal trajectories. In contrast, the baseline predictions show larger deviations, with some extending well beyond the reference trajectory region.

A potential explanation for the larger baseline tracking errors
is that control prediction errors can accumulate during rollout due to the chaotic nature of the CR3BP.
An error in one predicted control can move the spacecraft away
from the reference trajectory, and this deviation can be further amplified by the unstable part of the CR3BP dynamics. Both models are rolled out through the same dynamics, but once the spacecraft deviates from
the reference, the baseline transformer may encounter states
poorly represented in its training data. Subsequent prediction
errors can then compound, as is well known in nonlinear control theory~\cite{Khalil:1173048}. The contractive transformer, on the other hand, is trained on perturbed
state histories paired with TV-LQR-corrected control targets to reduce the contraction residual~\eqref{eq:contraction_residual}.
This helps it actively correct trajectory deviations and suppress the accumulation of prediction errors during rollout, \emph{even without access to the reference trajectory}, as implied in Theorem~\ref{thm:discrete_trajectory_error_bound}.

\begin{figure}[!htbp]
    \centering
    \includegraphics[width=\textwidth]
    {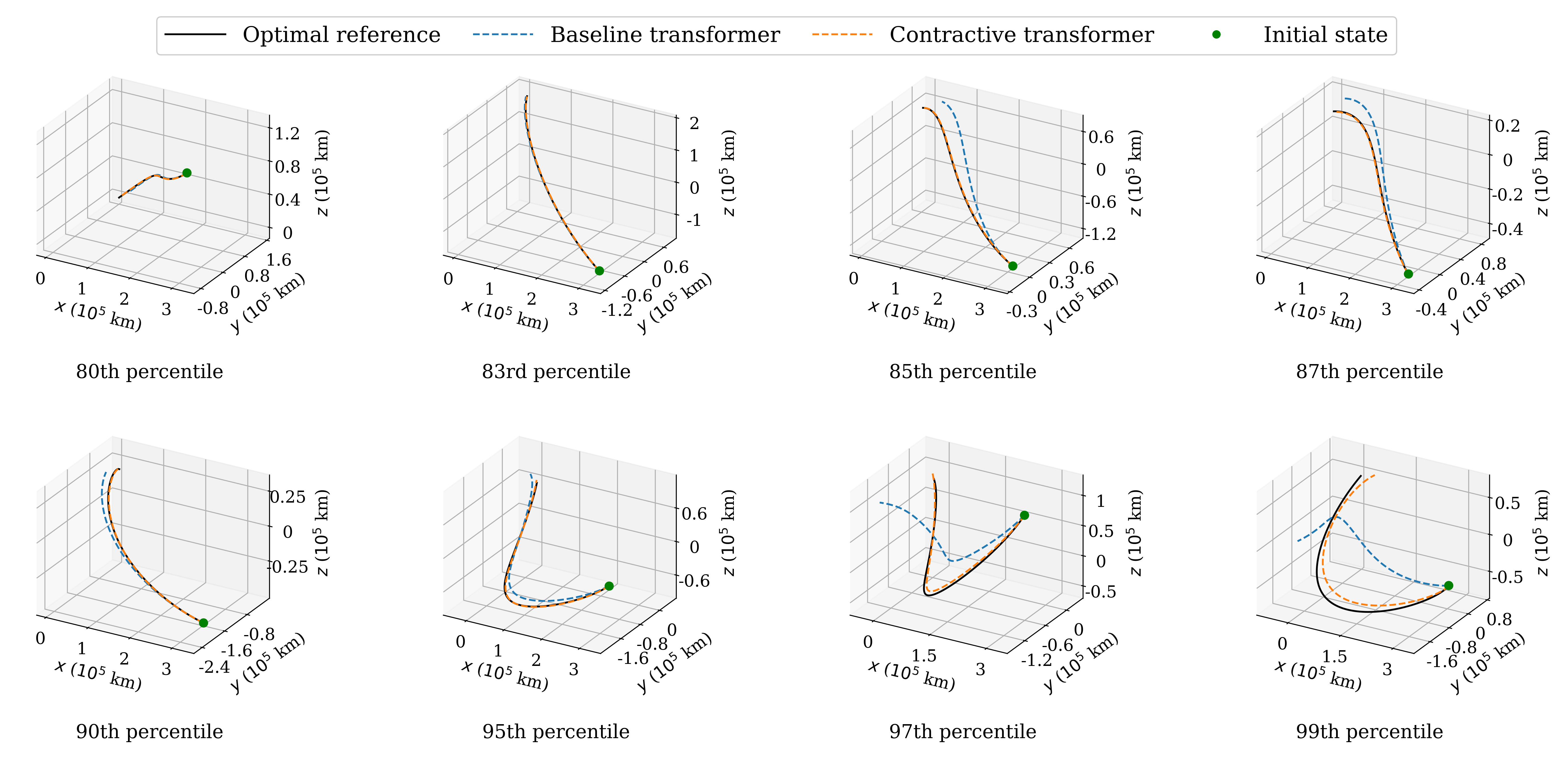}
    \caption{Comparison of optimal reference trajectories and rollouts
    generated by the baseline and contractive transformers for eight test
    cases. Cases were selected near the 80th, 83rd, 85th, 87th, 90th,
    95th, 97th, and 99th percentiles of the contractive transformer's mean
    position tracking error among test cases completed by both models.
    Black solid curves indicate optimal references. Blue and orange
    dashed curves indicate baseline and contractive transformer rollouts,
    respectively. Green markers indicate the initial positions.}
    \label{fig:trajectory_examples}
\end{figure}

To examine individual predictions in greater detail,
Fig.~\ref{fig:trajectory_examples} presents eight test cases
selected near the 80th, 83rd, 85th, 87th, 90th, 95th, 97th,
and 99th percentiles of the contractive model's mean position
tracking error. Each panel compares both models with the
optimal reference for the same test problem. These examples
illustrate performance in the upper portion of the contractive model's error distribution. Note that the percentile labels do not describe
the baseline model's ranking.

For the cases near P80--P95, the contractive transformer's predictions closely follow the optimal reference trajectories.
The baseline transformer also performs well in some cases, particularly P80 and P83, but shows larger deviations in others.
In the P80 case, for example, the baseline prediction follows the optimal path closely but fails to reach the desired terminal position.
The difference is particularly clear at P97, where the baseline prediction deviates substantially from the optimal trajectory while the contractive transformer maintains relatively accurate tracking. At P99, both models show
noticeable deviations. However, the contractive transformer's prediction
more closely preserves the overall shape of the optimal
trajectory. These examples also illustrate the remaining
tracking errors in the upper tail of the contractive model's
error distribution.

\begin{figure}[!htbp]
    \centering
    \includegraphics[width=0.95\textwidth]
    {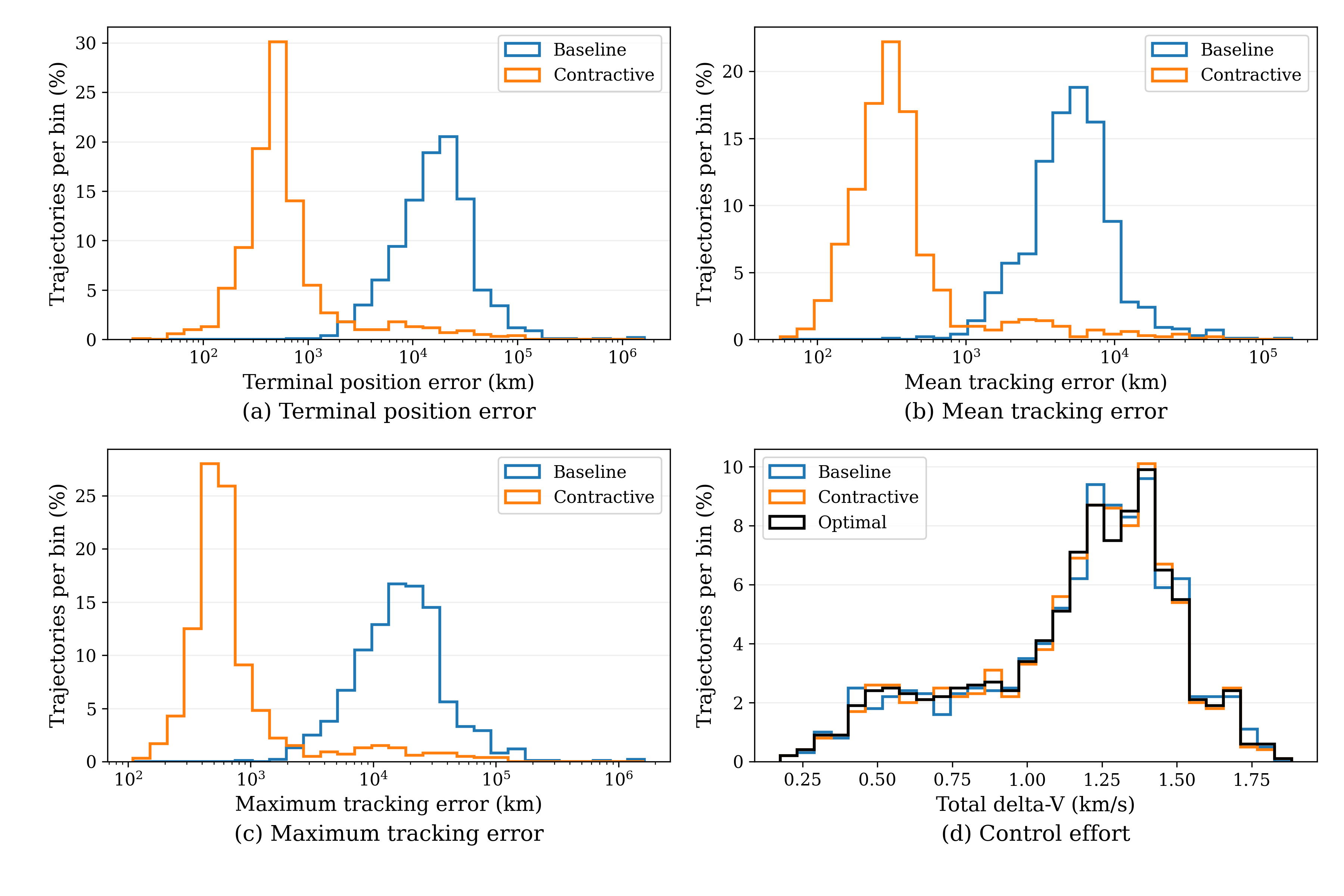}
    \caption{Prediction-performance distributions over 1,000
    held-out test cases: (a) terminal position error, (b) mean tracking error,
    (c) maximum tracking error, and (d) total $\Delta V$.}
    \label{fig:prediction_histograms}
\end{figure}

We systematically quantify prediction performance over the full test
set using terminal position error relative to the desired final
position, mean and maximum position tracking errors relative to the
optimal reference, and total $\Delta V$. Here, mean tracking error
denotes the position error averaged along each individual trajectory.
The reported percentiles are calculated across test cases.
Figure~\ref{fig:prediction_histograms} shows the distributions of these
four metrics, and Table~\ref{tab:prediction_metrics} summarizes their
percentile values. Each histogram uses 30 bins, with bin heights
representing the percentage of trajectories from each model that
fall within the corresponding bin. The three position-error panels use logarithmic
horizontal axes to display the broad error ranges, while the total
$\Delta V$ panel uses a linear axis. The contractive model's position-error
distributions are concentrated at substantially lower values than those
of the baseline model. In contrast, the total $\Delta V$ distributions
largely overlap.
At the 80th percentile, the contractive transformer achieves terminal
position, mean tracking, and maximum tracking errors of 879 km,
483 km, and 970 km, respectively, compared with 29,260 km,
8,131 km, and 29,776 km for the baseline transformer. These correspond
to reductions of approximately 97.0\%, 94.1\%, and 96.7\% in the
respective percentile values. The corresponding
80th-percentile total $\Delta V$ values are comparable, at
1.424 km/s for the contractive model and 1.431 km/s for the baseline model.

\begin{table}[!htbp]
    \centering
    \caption{Prediction-performance percentiles over 1,000 held-out
    test cases. Percentiles are computed separately for each metric
    across test cases.}
    \label{tab:prediction_metrics}
    \small
    \setlength{\tabcolsep}{4pt}
    \renewcommand{\arraystretch}{1.15}
    \begin{tabular}{llrrrrrr}
        \toprule
        Metric & Model & P50 & P80 & P85 & P90 & P95 & P99 \\
        \midrule
        Terminal position error (km)
        & Baseline & 16,628 & 29,260 & 33,214 & 41,625 & 60,759 & 134,540 \\
        & Contractive & 501 & 879 & 1,161 & 2,209 & 9,391 & 39,336 \\
        \midrule
        Mean tracking error (km)
        & Baseline & 5,218 & 8,131 & 8,895 & 10,146 & 14,875 & 37,958 \\
        & Contractive & 302 & 483 & 598 & 980 & 3,255 & 14,885 \\
        \midrule
        Maximum tracking error (km)
        & Baseline & 16,694 & 29,776 & 33,647 & 43,904 & 68,365 & 147,215 \\
        & Contractive & 567 & 970 & 1,251 & 2,332 & 11,796 & 57,176 \\
        \midrule
        Total $\Delta V$ (km/s)
        & Baseline & 1.241 & 1.431 & 1.476 & 1.525 & 1.626 & 1.744 \\
        & Contractive & 1.231 & 1.424 & 1.471 & 1.518 & 1.611 & 1.706 \\
        \bottomrule
    \end{tabular}
\end{table}

Although the contractive transformer reduces tracking errors, some test cases still have large position errors. At the 99th percentile, its mean position tracking error is 14,885~km and its terminal position error is 39,336~km. Overall, the contractive transformer improves trajectory tracking
and terminal accuracy across all reported percentiles, with
comparable total $\Delta V$ for the two models. 
In our Earth--Moon transfers, the transformer
trained on disturbed rollouts with TV-LQR control targets
achieves lower position tracking errors than the baseline even
under disturbance-free test conditions.

\subsection{Evaluation of Conformally Certified Trajectory Tracking Error Bounds}

Although the contractive transformer achieves low tracking errors
for most test problems, empirical prediction accuracy alone
does not provide a probabilistic guarantee for unseen
trajectories. We therefore evaluate the metric-weighted
error bound in \eqref{eq:metric_error_bound} and the
corresponding position-error bound in
\eqref{eq:position_error_bound} in Theorem~\ref{thm:discrete_trajectory_error_bound} for both the baseline
and contractive transformers.

The 1,000 calibration trajectories are divided into two
disjoint subsets: 300 trajectories for parameter tuning
and 700 trajectories for final conformal calibration.
Both models use the same subsets, with tuning and calibration
performed independently for each model.
Along each optimal trajectory, we construct the metric sequence
$\{M_k\}_{k=0}^{N}$ using the TV-LQR gains $K_k$ from
\eqref{eq:tvlqr_gain}. Let
\begin{equation}
    Q_M = \operatorname{diag}(w_M I_3,I_3),
\end{equation}
where $w_M>0$ weights the position components and the
velocity components have unit weight. Starting from $M_N=Q_M$,
we compute the metric backward for $k=N-1,\ldots,0$ as
\begin{equation}
    M_k =
    \left(F_{x,k}-F_{u,k}K_k\right)^\top
    M_{k+1}
    \left(F_{x,k}-F_{u,k}K_k\right)
    + Q_M.
    \label{eq:metric_recursion}
\end{equation}
On the tuning subset, we sweep the position weight
$w_M \in \{1,10,10^2,10^3,10^4,10^5,10^6\}$
and the trajectory contraction factor
$\alpha \in \{0.10,0.30,0.50,0.70,0.80,0.90,0.95,
0.98,0.99,0.999\}$.
We select the pair $(w_M,\alpha)$ that minimizes the maximum
position-error bound over the trajectory horizon.

With $w_M$ and $\alpha$ fixed, we compute the calibration scores
using the remaining 700 trajectories at the prescribed coverage
level $1-\delta=0.80$. For the metric calculation, we form
$\bm{e}_k$ by dividing the position error by $a$ and the velocity
error by $a\omega$. The resulting conformal quantile $Q$
determines the bound $B_k$ on the metric-weighted error
$W_k=\sqrt{\bm{e}_k^\top M_k\bm{e}_k}$ through
\eqref{eq:metric_error_bound}. Since $M_k\succeq Q_M$,
the physical position error satisfies
$\|\bm{r}_k-\bar{\bm{r}}_k\|_2 \leq (a/\sqrt{w_M})W_k$.
We therefore use $(a/\sqrt{w_M})B_k$ as the position-error
bound in kilometers.

The selected parameters for both models are
$w_M=10^6$ and $\alpha=0.10$.
The final calibrated thresholds are $Q=407.06$ for
the baseline transformer and $Q=18.36$ for the contractive
transformer. The corresponding maximum metric-weighted
error bounds are 452.29 and 20.40,
respectively. The maximum position-error bounds are 173,861~km for the baseline transformer
and 7,842~km for the contractive transformer.

Under the exchangeability assumptions of conformal
prediction, each calibrated construction provides at
least 80\% marginal trajectory coverage, meaning that the error remains within the corresponding bound at every time node simultaneously. This guarantee is marginal over the calibration data and a new trajectory.

We evaluate the fixed bounds on the same 1,000 held-out
test problems. For each problem, the rollout from each
model is compared with its corresponding optimal
reference. A trajectory is counted as covered if its
observed error remains within the corresponding bound
at every time node.

\begin{figure}[htbp]
    \centering
    \includegraphics[width=\linewidth]{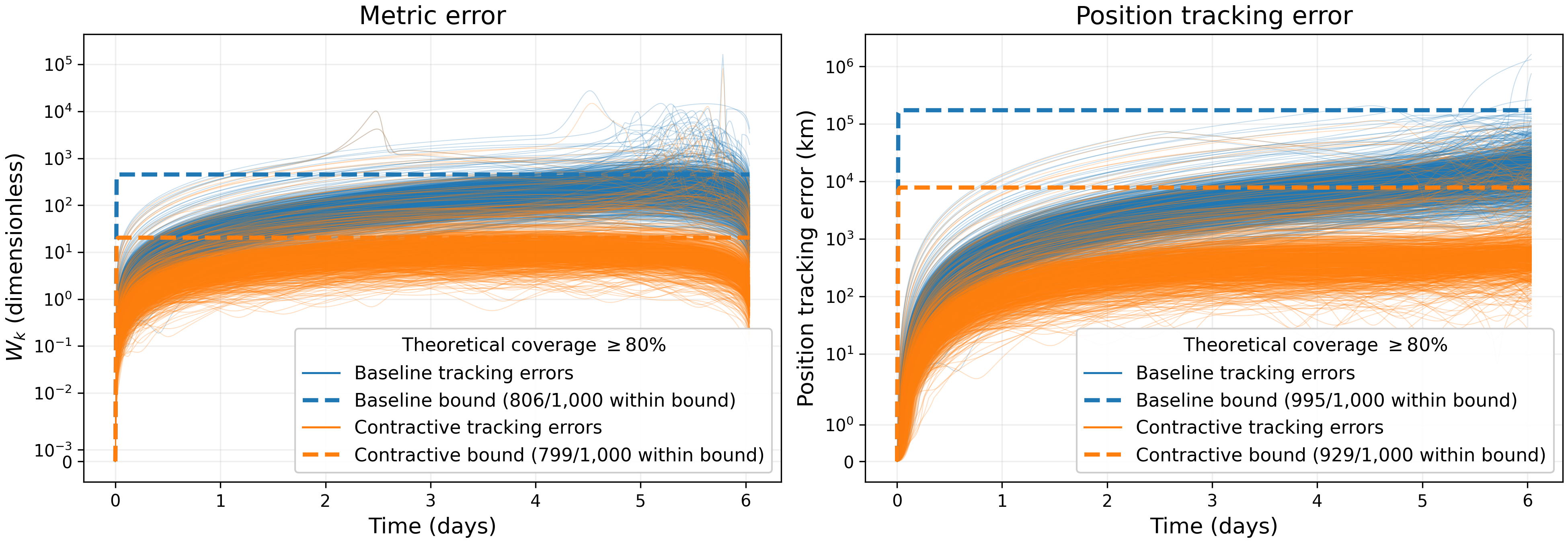}
    \caption{Tracking errors and calibrated bounds for the baseline
    (blue) and contractive (orange) transformers on 1,000 held-out test
    problems. The left panel shows the metric-weighted state error
    $W_k$ and its bound $B_k$. The right panel shows the Euclidean position tracking error and its calibrated bound, both in kilometers.
    Thin solid curves show individual test trajectories' errors.
    Dashed curves show the calibrated bounds. Under exchangeability,
    each bound has at least 80\% marginal coverage for a new trajectory.
    The legend counts how many test trajectories stayed at or below
    the corresponding bound at every time step.}
    \label{fig:trajectory_error_bounds}
\end{figure}

Figure~\ref{fig:trajectory_error_bounds} compares the
observed errors with the calibrated bounds.
For the baseline transformer, 806 of the 1,000 test
trajectories satisfy the metric-weighted error bound
and 995 satisfy the position-error bound, corresponding
to empirical coverage rates of 80.6\% and 99.5\%,
respectively. For the contractive transformer, the
corresponding counts are 799 and 929, yielding empirical
coverage rates of 79.9\% and 92.9\%.

The 80\% guarantee is marginal over the calibration set and a new test trajectory. Here, we calibrate each model's bound once using the same 700 calibration trajectories. The fraction of test trajectories satisfying that bound can therefore fall below 80\%, as observed for the contractive transformer. The position-error bounds
cover more trajectories because a trajectory can satisfy the
position-error bound even when it exceeds the metric-weighted
bound.
Compared with the baseline transformer, the contractive transformer
reduces both the maximum metric-weighted error bound and the
maximum Euclidean position-error bound by a factor of approximately
22, corresponding to a reduction of approximately 95.5\%.
Thus, the contractive transformer provides bounds that are more than
one order of magnitude tighter at the same prescribed coverage level.

\subsection{Warm-Start and Cold-Start Solver Performance}

We compare contractive-transformer warm starts with cold starts
on the same 1,000 held-out test problems to assess the reduction
in optimization iterations. Both initialization strategies use the same optimizer,
solver settings, and stopping criteria.
A run is classified as successful if its returned trajectory
is finite and its terminal position error relative to the
desired final position is below $1$~m.
When initialized with a trajectory generated by the contractive transformer, the hybrid iLQR/DDP solver meets this criterion on 999 of the 1,000 test problems. For these cases, we compare the solver iteration counts for warm and cold starts.

\begin{figure}[htbp]
    \centering
    \begin{subfigure}{0.48\textwidth}
        \centering
        \includegraphics[width=\linewidth]
        {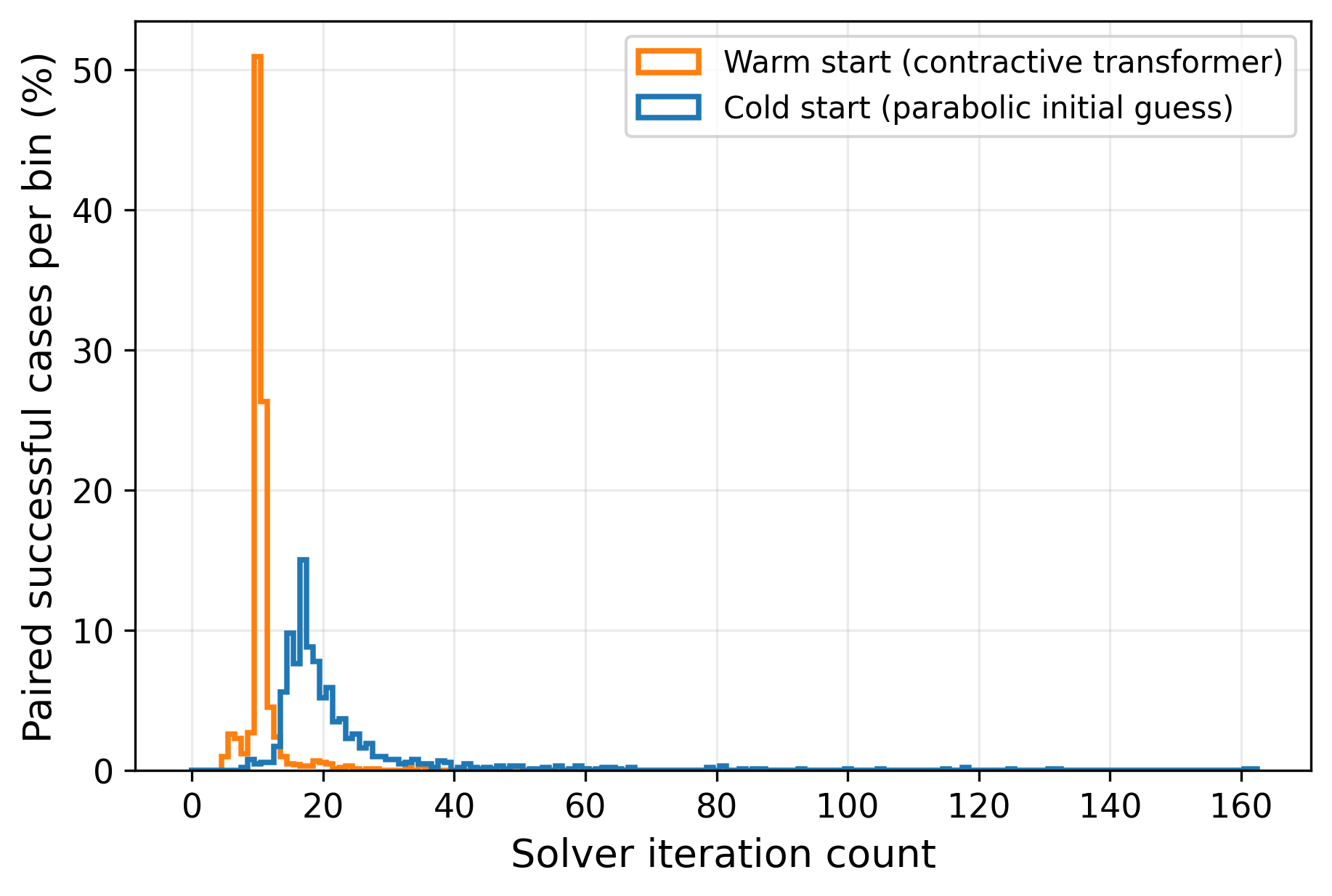}
        \caption{Iteration distribution}
        \label{fig:iteration_histogram}
    \end{subfigure}
    \hfill
    \begin{subfigure}{0.48\textwidth}
        \centering
        \includegraphics[width=\linewidth]
        {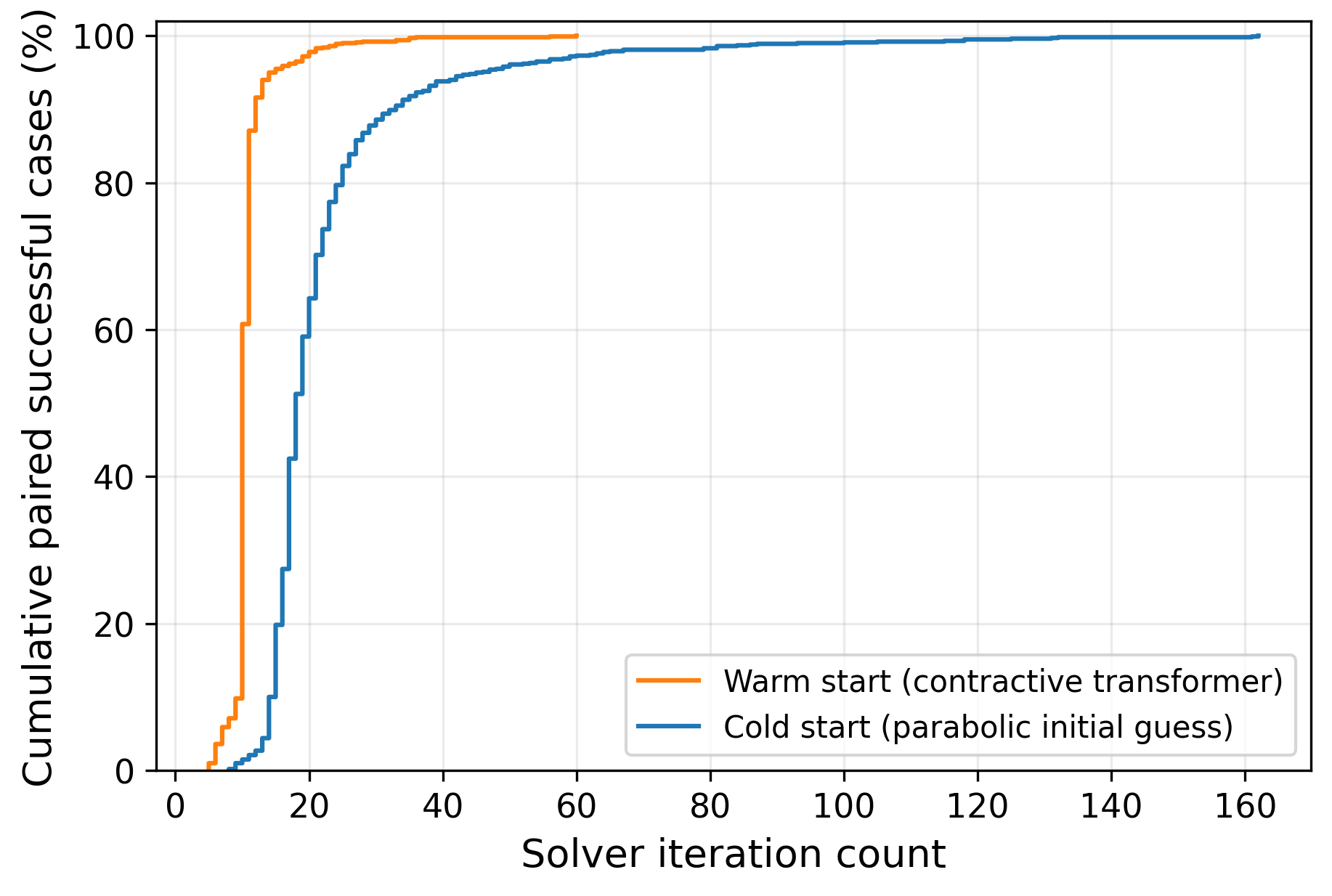}
        \caption{Empirical cumulative distribution}
        \label{fig:iteration_cdf}
    \end{subfigure}
    \caption{Solver iterations until stopping for
    contractive-transformer warm starts and cold starts on
    the 999~held-out test problems for which both methods
    succeed. (a) Percentage of cases in each bin, using
    bins of width one iteration. (b) Percentage of cases
    that stop within a given number of iterations.}
    \label{fig:warm_cold_iterations}
\end{figure}

Figure~\ref{fig:warm_cold_iterations} shows that warm starts
require substantially fewer solver iterations.
The warm-start distribution is concentrated near
10 iterations, whereas the cold-start distribution is
broader and has a longer upper tail.
The 80th-percentile iteration count is 11 for warm starts,
compared with 25 for cold starts.
Across the paired successful cases, the mean iteration
count decreases from 22.51 to 10.84, a reduction of
approximately 51.9\%.
Warm starts require fewer iterations in 998 of the
999 paired successful cases. In the remaining case,
the warm start requires 20 iterations, compared with
18 for the cold start.

\begin{table}[htbp]
    \centering
    \caption{Percentiles of solver iterations until stopping
    over the 999 paired successful test problems.
    Noninteger values result from percentile interpolation.}
    \label{tab:optimization_iterations}
    \small
    \setlength{\tabcolsep}{6pt}
    \begin{tabular}{lrrrrrr}
        \toprule
        Initialization & P50 & P80 & P85 & P95 & P97 & P99 \\
        \midrule
        Warm start & 10 & 11 & 11 & 14.10 & 19 & 25.04 \\
        Cold start & 18 & 25 & 27 & 45.10 & 59 & 93.14 \\
        \bottomrule
    \end{tabular}
\end{table}

Table~\ref{tab:optimization_iterations} shows lower
warm-start iteration counts at every reported percentile.
The median decreases from 18 to 10 iterations, while
the 99th percentile decreases from 93.14 to 25.04 iterations.
These correspond to cold-to-warm percentile ratios of
1.80 and 3.72, respectively, indicating a particularly
large reduction in the upper tail of the iteration
distribution.

Since different initializations can produce different
solutions, we also compare the final trajectories obtained
using warm starts and cold starts.
Among the 999 successful warm-start cases, 909
(approximately 91.0\%) produce trajectories whose maximum
Euclidean position difference from the corresponding
cold-start solution is below 1~m,
across corresponding time nodes.
Thus, most successful warm-start solutions closely agree
with their corresponding cold-start solutions while
requiring fewer iterations.

\section{Conclusion}
\label{sec:conclusion}

This paper presents the contractive transformer, a nonlinear feedback-correction-based transformer for warm-starting
Earth--Moon trajectory optimization under CR3BP dynamics.
Training on perturbed state histories and feedback-corrected
control targets improves prediction accuracy compared with
a baseline transformer trained without feedback corrections. By integrating contraction analysis with conformal prediction, we establish geometric upper bounds on closed-loop trajectory tracking errors with finite-sample statistical coverage guarantees, \emph{without requiring the reference trajectory at inference}.

On 1,000 held-out test problems, the contractive transformer
reduces the 80th-percentile terminal position, mean tracking,
and maximum tracking errors by approximately 97.0\%, 94.1\%,
and 96.7\%, respectively, while maintaining comparable
total $\Delta V$.
At a prescribed trajectory coverage level of 80\%,
the contractive transformer's maximum metric-weighted and
Euclidean position-error bounds are approximately 22 times
smaller than those of the baseline transformer.
The contractive model achieves empirical trajectory coverages
of 79.9\% and 92.9\% for the metric-weighted and
position-error bounds, respectively.
Contractive-transformer warm starts also reduce the optimization
effort of the hybrid iLQR/DDP solver.
Warm-started optimization succeeds on 999 of the 1,000 test
problems and requires fewer iterations than cold-start
optimization in 998 of the 999 paired successful cases.
The mean iteration count decreases by approximately 51.9\%,
and the 99th-percentile count decreases from 93.14 to 25.04.

\section*{Acknowledgments}
This work benefited from technical discussions within DARPA’s Safe and Assured Foundation Robots for Open eNvironments (SAFRON) Program, under contract number HR0011-25-3-0331. The authors used DeltaAI to train the transformer models. DeltaAI is a joint computing resource of the University of Illinois Urbana-Champaign and its National Center for Supercomputing Applications, supported by the State of Illinois and the National Science Foundation under award OAC~2320345. The authors used Claude (Anthropic) to assist with coding and ChatGPT (OpenAI) to refine portions of the manuscript text and assist with figure preparation. The authors verified the code and take sole responsibility for all technical content.

\bibliography{sample}
\end{document}